\documentclass[lettersize,journal,comsoc]{IEEEtran}
\IEEEoverridecommandlockouts
\usepackage{acronym} 

\usepackage{pgfplots}
\usepackage{tikz}
\usetikzlibrary{calc}
\makeatletter
\newcommand{\gettikzxy}[3]{%
  \tikz@scan@one@point\pgfutil@firstofone#1\relax
  \edef#2{\the\pgf@x}%
  \edef#3{\the\pgf@y}%
}
\usetikzlibrary{spy,backgrounds}
\usepackage{mathrsfs}
\usepackage{booktabs} % for better table formatting
\usepackage{amsmath}
\usepackage{graphicx} %use graph format
\usepackage{epstopdf}
\usepackage{amssymb}
\usepackage{amsfonts}
\usepackage{amsthm}
\usepackage{cite}
\usepackage{bm,comment}
\usepackage{algorithm}
\usepackage{algpseudocode}

\usepackage{subeqnarray}
\usepackage{array}
\newcolumntype{C}[1]{>{\centering\arraybackslash}p{#1}}
\usepackage[caption=false,font=normalsize,labelfont=sf,textfont=sf]{subfig}
\usepackage{multicol}
\usepackage{multirow}
\usepackage{diagbox}

\usepackage{stfloats}
\usepackage{float}
\usepackage{color}
\usepackage{cases}
\usepackage{lipsum}

\usepackage[bookmarks,colorlinks]{hyperref} % create hyperlinks
\hypersetup{colorlinks,citecolor= blue,filecolor= blue,linkcolor= blue,urlcolor=blue}
\allowdisplaybreaks
\usepackage{stfloats}

\begin{document}
\setlength{\textfloatsep}{4pt}
\bstctlcite{IEEEexample:BSTcontrol}

\title{Federated Learning Strategies for Scalable Distributed Beamforming in LEO Satellite Networks}

\author{Ali Hanif,  Nour Kouzayha, \IEEEmembership{Member, IEEE}, Hesham ElSawy, \IEEEmembership{Senior Member, IEEE}, and\\ Tareq Y. Al-Naffouri, \IEEEmembership{Fellow, IEEE}
\thanks{A. Hanif, N. Kouzayha, and  T. Y. Al-Naffouri are with the Department of Electrical and Computer Engineering, King Abdullah University of Science and Technology  (KAUST), Saudi Arabia (email: \{ali.hanif, nour.kouzayha, tareq.alnaffouri\}@kaust.edu.sa).  H. ElSawy is with the School of Computing, Queen’s University, Kingston, Canada. (email: hesham.elsawy@queensu.ca).}}

\maketitle

\begin{abstract}
Conventional beamforming schemes for terrestrial communications rely on instantaneous channel state information (iCSI) and solving complex nonconvex optimization problems. However, acquiring reliable iCSI in low Earth orbit (LEO) satellite communication is challenging owing to severe signal attenuation, long propagation delay, and short coherence time. %This challenge affects both time division duplex and frequency division duplex LEO communication systems. 
Existing deep learning (DL)-based LEO beamforming approaches typically rely on iCSI prediction and centralized processing, which can be unreliable because they depend on channel correlation and are difficult to scale with network size. In this paper, we develop statistical CSI (sCSI)-based learning frameworks for hybrid beamforming in cooperative multi-LEO satellite networks. First, we propose a DL-aided centralized beamforming approach that directly designs digital beamformers from locally constructed analog beamformers and sCSI, avoiding iCSI acquisition, channel prediction, and iterative online optimization. To enable scalable distributed implementation, the centralized framework is further extended through vertical federated learning (VFL) and horizontal federated learning (HFL). The VFL framework jointly trains satellite-specific models using a globally evaluated sum rate objective while enabling fully local inference. The HFL framework further reduces communication overhead by restricting information exchange to model parameters only and employs a locally computable interference-aware beamforming objective.
%To overcome the link-budget limitations of single satellite systems and enhance communication coverage, cooperative multi-LEO communication is adopted. The proposed approach relies solely on statistical CSI (sCSI) for hybrid beamforming. A simple yet effective analog beamformer design is employed for beam alignment. Finally, the digital beamformer design is accomplished using a deep convolutional neural network (CNN) to reduce the complexity compared to optimization-based methods.          
Numerical results demonstrate that the proposed learning-based beamforming schemes achieve similar performance while avoiding iCSI acquisition or channel prediction and reducing design complexity and communication overhead significantly relative to centralized and distributed optimization-based benchmarks, providing favorable scalability for large cooperative LEO satellite networks.
\end{abstract}
\begin{IEEEkeywords}
LEO, hybrid beamforming, CSI, deep learning.
\end{IEEEkeywords}

\section{INTRODUCTION}
\IEEEPARstart{S}{}ixth-generation (6G) networks are envisioned to close the persistent digital divide that continues to leave a substantial share of the world's population unconnected  \cite{ituoffline}, with ubiquitous coverage recognized as a defining goal for future 6G networks \cite{IMT2030}. Non-terrestrial networks (NTNs), comprising airborne and spaceborne platforms such as high-altitude platforms and satellites, are expected to play a crucial role in realizing this vision by extending communication services to remote and sparsely populated regions where terrestrial infrastructure is difficult or economically impractical to deploy \cite{heo2023mimo,andrews20246,salem2023exploiting}. NTNs can also provide resilient communication links during natural disasters and other emergencies in which terrestrial networks are disrupted or unavailable.

Among the different satellite platforms, low Earth orbit (LEO) satellite systems are particularly attractive because their relatively low orbital altitude and dense constellation deployment offer reduced propagation latency, stronger received signals, and shorter revisit intervals compared with higher-orbit satellite systems \cite{liu2021leo}. These characteristics make LEO constellations promising for both communication and positioning services in 6G and beyond \cite{heo2023mimo,ferre2022leo,zheng2024leo}. %Nevertheless, the conventional single-satellite service architecture is constrained by the limited link budget and antenna aperture available at an individual satellite, while reliable channel state information acquisition is further complicated by long propagation distances, high satellite mobility, and rapidly time-varying channels \cite{heo2023mimo,li2023channel,10750262,12}. Although Doppler compensation can partially mitigate channel-aging effects \cite{10750262,li2023channel,930095}, it cannot fully overcome the severe propagation loss inherent in satellite links. Consequently, cooperative multi-LEO communication has received increasing attention, whereby several satellites interconnected through inter-satellite links jointly serve the user terminals (UTs) \cite{zhang2025positioning,9939157,zhang2024multi}. Such cooperation effectively forms a distributed large-scale antenna array, improving the link budget, spatial processing capability, communication reliability, and achievable data rate beyond what can be provided by a single LEO satellite.

Beamforming is crucial for enhancing the communication quality of massive multiple-input multiple-output (mMIMO) LEO satellite systems, as it compensates for severe path loss and mitigates interference~\cite{12,deep1}. However, the conventional single-satellite service architecture is constrained by the limited power budget and antenna aperture available at each satellite. Consequently, cooperative multi-LEO communication has received increasing attention, whereby several satellites interconnected through inter-satellite links jointly serve user terminals (UTs) \cite{9939157,abdelsadek2023broadband,10851844,zhang2024multi,cellfreentn,zhang2025enabling}. Such cooperation effectively forms a distributed large-scale antenna array, improving the link budget, communication reliability, and achievable data rate beyond what can be provided by a single LEO satellite.
The distributed massive MIMO concept was proposed in \cite{9939157,abdelsadek2023broadband}, showing that jointly serving UTs by multiple LEO satellites effectively synthesizes a larger antenna array, enabling distributed beamforming and higher communication rates. The work in \cite{zhang2024multi} proposes a joint hybrid beamforming and user-scheduling scheme for cooperative LEO satellite networks. In \cite{10851844}, a multi-satellite cooperative communication and sensing algorithm is proposed by jointly optimizing communication beamforming and sensing waveform. A user-centric cooperative communication framework proposed in \cite{cellfreentn} dynamically performs LEO satellites clustering and coordinates their joint transmission to improve the spectral efficiency and coverage over conventional beam-centric systems.

Conventional beamforming schemes rely on instantaneous channel state information (iCSI) and iterative nonconvex optimization, both of which are particularly challenging in LEO satellite communications (SATCOM) due to the stringent link budgets, long propagation delays, fast time-varying channels, and limited onboard computational capabilities~\cite{heo2023mimo,li2023channel,12,zhang2024multi}. Long propagation delays and high LEO mobility cause severe channel aging, rendering iCSI acquisition unreliable for beamforming. In particular, uplink–downlink channel reciprocity is difficult to maintain in time-division duplex systems, while downlink iCSI feedback incurs substantial training overhead and latency in frequency-division duplex, further exacerbating channel aging effects~\cite{11,deep1,zhang2021deep}.

To address the channel aging problem, existing solutions in the literature can be broadly classified into channel tracking and channel prediction methods. Channel tracking techniques, such as Kalman filtering~\cite{11,lin2024joint,hanif2025}, require prior channel knowledge and incur high computational complexity. Alternatively, deep learning (DL)-based approaches use channel prediction to mitigate channel aging~\cite{Bakambekova2024Interplay,deep1,jiang2019neural,dlj,zhang2021deep}. 
In~\cite{deep1}, the authors proposed a hybrid DL architecture that combines convolutional, long short-term memory (LSTM), and fully connected layers for iCSI prediction. Additionally, a convolutional neural network (CNN) is employed to generate analog beamformers as part of the hybrid beamforming design. In~\cite{zhang2021deep}, a DL-based LEO satellite channel predictor (SCP) comprising LSTM units exploits temporal channel correlations for channel prediction. The work in \cite{dlj} proposes a supervised channel prediction scheme using CNN and LSTM, followed by multibeam precoding using a channel augmentation method based on a variational auto-encoder (VAE). However, these works rely on uplink–downlink channel correlation for prediction, which, while valid in quasi-static terrestrial settings, breaks in LEO SATCOM due to high mobility and large propagation delays. Such mappings are also environment-specific and exhibit poor generalization performance~\cite{alrabeiah2019deep,deep1}. Moreover, existing DL-based beamforming works focus on single-satellite scenarios and do not consider cooperative multi-LEO communication~\cite{deep1,Bakambekova2024Interplay,dlj}.
%However, these works rely heavily on uplink-downlink channel correlation for channel prediction. While such mapping is generally valid in terrestrial systems with a quasi-static communication environment, its applicability to the LEO SATCOM scenario remains questionable due to the high mobility of LEO satellites and significant propagation delays~\cite{alrabeiah2019deep,deep1}. Additionally, such channel mappings are environment-specific, leading to degraded generalization performance when the propagation environment changes significantly~\cite{alrabeiah2019deep}. Furthermore, these works are limited to single satellite scenarios and do not consider the practical and realistic setting of multi-LEO communication.

In addition to their reliance on iCSI, another key limitation of the networked LEO satellite beamforming approaches is their reliance on a centralized optimization paradigm. In this architecture, each satellite forwards its CSI to a central processing satellite, which jointly computes the beamformers for all satellites and subsequently transmits the optimized beamformers back to the respective satellites \cite{deep1,zhang2024multi,9939157,bacci2023formation,fedarc}. Such a design fully exploits network-wide information and can achieve good beamforming performance. However, as LEO constellations continue to scale, centralized processing becomes increasingly challenging due to the growing computational burden at the central processor, the signaling overhead and latency associated with collecting information from multiple satellites, and potential data privacy concerns\cite{isl}.
These limitations motivate the evolution toward distributed beamforming schemes\cite{zhang2025enabling,FL}. Instead of continuously transferring local CSI information to a central processor, each satellite can perform local computation while collaborating with the rest of the network to achieve a shared objective. This distributed beamforming can be achieved using optimization-based methods or federated learning (FL) \cite{flbasic}. 
Optimization-based beamforming methods require solving computationally intensive nonconvex optimization problems \cite{elbir2023twenty}, whereas FL can offer a computationally attractive solution suitable for limited onboard LEO processing capabilities.

The work in \cite{FL} uses FL for distributed beamforming in LEO satellite networks but assumes perfect iCSI, adopts a suboptimal codebook-based approach, neglects the effect of IUI, and focuses on analog beamforming at the satellites. In \cite{zhang2025enabling}, scalable distributed beamforming schemes over networked LEO satellite systems are proposed that rely on statistical channel state information (sCSI), thereby sidestepping the need for iCSI acquisition. 

Motivated by the above discussion, this paper develops a centralized DL-aided hybrid beamforming framework for cooperative LEO satellite networks based solely on sCSI. Unlike the sCSI-based optimization approaches in~\cite{zhang2025enabling}, the proposed framework replaces iterative online digital beamformer optimization with low-complexity neural network inference, while retaining geometry-based analog beamforming. Building upon this centralized design, which serves as a performance benchmark, we further develop two FL-based distributed beamforming schemes with different coordination requirements. Specifically, the proposed vertical federated learning (VFL) framework jointly trains satellite-specific models using a globally coupled sum-rate objective while enabling fully local inference. In contrast, the horizontal federated learning (HFL) framework relies on model parameter aggregation and introduces a locally computable interference-aware loss function to enable independent local training without exchanging channel information or beamforming variables. Unlike the FL-based beamforming approach in~\cite{FL}, which relies on iCSI and codebook-based analog beamforming, the proposed schemes leverage sCSI and learn digital beamformers for cooperative multi-LEO transmission. The main contributions of this paper are summarized as follows:

%Motivated by the above discussion, this paper first develops a centralized DL-aided beamforming framework for networked LEO satellites based solely on sCSI. The centralized design serves as the performance benchmark and demonstrates that near-optimal beamforming performance can be achieved without iCSI acquisition or iterative nonconvex optimization. Building upon this framework, the proposed scheme is then extended to two FL-based distributed beamforming schemes, namely vertical federated learning (VFL) and horizontal federated learning (HFL), that preserve the performance advantages of centralized learning while substantially improving scalability.

%By eliminating the need iCSI acquisition or channel prediction, the proposed approach directly addresses channel aging in LEO systems.% (ii) considering cooperative multi-LEO communication scenario, which is both more practical and mitigates the inherent limitations of single satellite systems; and (iii) reducing computational complexity by eliminating the need of a separate deep neural network for channel prediction. Moreover, by leveraging a CNN for beamforming optimization, the complexity is reduced compared to solving the complex nonconvex problem using conventional optimization-based methods. The main contributions of this paper are summarized as follows.
\begin{itemize}
    \item \textbf{Centralized sCSI-based learning framework:} A centralized CNN-based hybrid beamforming framework is proposed for cooperative multi-LEO SATCOM using only sCSI. By combining geometry-based analog beamforming with learned digital beamforming, the proposed framework avoids instantaneous channel prediction and reduces the dimensionality of the learning problem from the antenna domain to the radio frequency (RF) chain domain. 
    %A centralized CNN-based hybrid beamforming framework is proposed for cooperative multi-LEO SATCOM using only sCSI. This work addresses key research gaps in existing DL-based works on hybrid beamforming for LEO SATCOM by: (i) leveraging sCSI to avoid unreliable channel prediction; (ii) considering cooperative multi-LEO operation for improved performance over single-satellite systems; and (iii) reducing complexity by eliminating the need for a separate channel prediction neural network and by reducing the dimensionality of the learned beamforming problem from the antenna domain to the radio frequency (RF) chain domain.
    
    \item \textbf{VFL-based distributed beamforming:} %The centralized framework is extended to FL-based distributed beamforming schemes that enable collaborative model training among satellites while avoiding centralized processing, thereby improving scalability through reduced computational complexity and communication overhead. 
    We propose a VFL-based distributed beamforming scheme in which each satellite maintains and trains its own local CNN using satellite-specific information, while a central node evaluates the global sum rate objective during offline training. Once trained, the local satellite models generate their beamformers independently using only local information, eliminating inter-satellite communication overhead during online beamforming.

    \item \textbf{HFL-based distributed beamforming:} We develop an HFL-based beamforming architecture that keeps the entire local training process at the satellites and requires only model aggregation at the central node. To address the inability to evaluate the globally coupled sum rate objective using local information, we propose a locally computable interference-aware loss function incorporating an interference-leakage-to-noise regularizer (ILNR), which explicitly penalizes interference leakage toward non-served UTs. This enables interference-aware local training without exchanging CSI or beamforming variables. The proposed HFL framework reduces training coordination requirements and communication overhead compared with VFL.
    
    %a novel decentralized loss function incorporating an interference-leakage-to-noise regularizer (ILNR), which explicitly penalizes the interference leakage toward non-served UTs. This enables interference-aware local training without requiring the exchange of CSI or beamforming variables. The proposed HFL framework achieves the lowest computational complexity and communication overhead among all considered schemes.
    
    \item \textbf{Performance and complexity evaluation:} We evaluate the proposed schemes against centralized, distributed, heuristic, and single-satellite benchmarks, in terms of achievable sum rate, computational complexity, and communication overhead. The results demonstrate that the proposed learning-based distributed schemes retain competitive beamforming performance while replacing iterative online optimization with low-complexity local inference.  In particular, VFL and HFL eliminate inter-satellite communication during online beamformer generation, providing favorable performance–complexity tradeoffs compared with the considered optimization-based benchmarks.
    %In particular, VFL and HFL eliminate online communication overhead during beamformer generation, while their computational complexity scales linearly with network size, compared with the cubic scaling of the benchmark approaches. %The tradeoff between centralized and distributed implementations is also analyzed in terms of achievable performance, computational complexity, scalability, and communication overhead.
\end{itemize}

\textbf{Organization:} The system model is presented in Section \ref{sec:system_model}. Section \ref{sec:proposed_cent} provides a detailed coverage of the proposed centralized beamforming framework, while FL-based distributed beamforming schemes are presented in Sections \ref{sec:vfl} and \ref{sec:hfl}. Numerical results are presented and discussed in Section \ref{sec:results} and the paper is concluded in Section \ref{sec:conclusion}.

\textbf{Notations:} Bold lower case letters (${\bf x}$) denote vectors and upper case letters (${\bf X}$) represent matrices. The identity matrix of $N\times N$ is denoted by ${\bf I}_N$ and $\mathbf{0}_N$ represents a length $N$ vector of zeros. Transpose, conjugate, and conjugate transposition are denoted by $(\cdot)^T$,$(\cdot)^*$, and $(\cdot)^H$, respectively. $\mathbb{E}{[\cdot]}$ and $\mathbb{V}{[\cdot]}$ are the expectation and variance operators, respectively. For a vector $\mathbf{a}$, its $\ell_2$-norm is expressed as $\|\mathbf{a}\|$. For a  matrix ${\bf X}$, its Frobenius norm is written as $\|\mathbf{X}\|_\text{F}$. Complex numbers are handled by $\Re\{a\}$ and $\Im\{a\}$ for their real and imaginary parts. The Kronecker product is denoted by $\otimes$. $\mathcal{C N}(\boldsymbol{\mu}, \mathbf{C})$ represents a circularly symmetric complex Gaussian distribution with mean vector $\boldsymbol{\mu}$ and covariance matrix $\mathbf{C}$. $\tilde{\mathcal{U}}$ denotes the complement of set $\mathcal{U}.$%A diagonal matrix made from vector $\mathbf{x}$ is written as $\operatorname{diag}(\mathbf{x})$. A block-diagonal matrix made from matrices $\mathbf{A}_1, \ldots, \mathbf{A}_N$ as $\operatorname{blkdiag}$ $\left(\mathbf{A}_1, \ldots, \mathbf{A}_N\right)$. 

\section{SYSTEM MODEL}\label{sec:system_model}
\begin{figure}
    \centering
\includegraphics[width=0.95\linewidth]{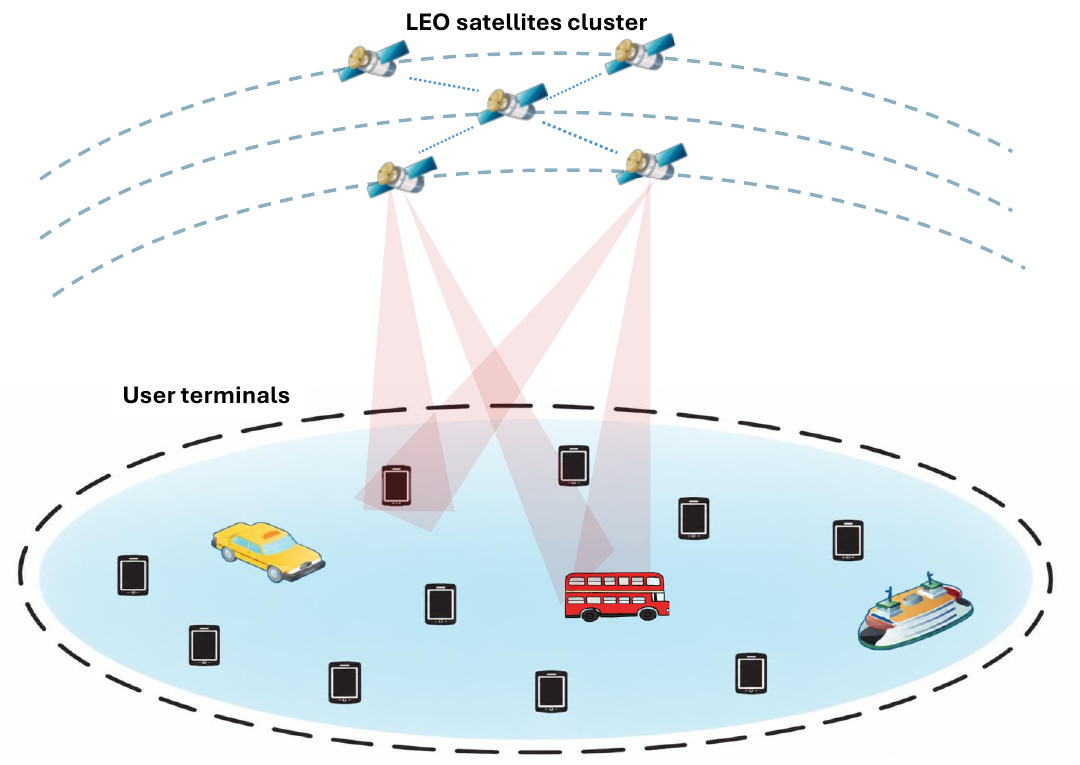}
    \caption{A cluster of LEO satellites traverses orbit while delivering cooperative downlink communication services to UTs.}
    \label{fig:system}
\end{figure}

As illustrated in Fig. \ref{fig:system}, we consider a cluster of $S$ LEO satellites cooperatively serving $U$ single-antenna UTs in the downlink using hybrid beamforming. Due to the limited number of on-board RF chains imposed by hardware complexity and power constraints, hybrid analog–digital beamforming offers an effective tradeoff between performance and implementation cost for mMIMO LEO satellite systems. Each satellite is equipped with a uniform planar array (UPA) having $M=M_h \times M_v$ half-wavelength-spaced antennas, where $M_h$ and $M_v$ denote the numbers of antennas along the horizontal and vertical dimensions, respectively. Each satellite has $M_{\mathrm{RF}}=U$ RF chains where $M_{\mathrm{RF}}\ll M$.
\subsection{Channel Model} 
We consider an orthogonal frequency division multiplexing (OFDM) SATCOM system with $K$ subcarriers and center frequency $f_c$. Let $\Delta f =B/K$ and $T = 1/\Delta f$ denote the subcarrier spacing and OFDM symbol duration, respectively, where $B$ is the total bandwidth. The downlink channel $\mathbf{h}_{s,u}(t,k)$ from the $s$-th LEO satellite to the $u$-th UT during the $\ell$-th OFDM symbol over the $k$-th subcarrier is given as \cite{zhang2025enabling}

\begin{equation}
\begin{aligned}
    \mathbf{h}_{s,u}[\ell,k] &= \sum_{p=0}^{N_{s,u}} \alpha_{s,u,p} G({\theta}_{s,u,p}^{el})e^{j2\pi(\ell Tv_{s,u,p} - k\Delta f\tau_{s,u,p})}\\&\times\mathbf{a}(\boldsymbol{\theta}_{s,u,p}),
\end{aligned}
\label{ch1}
\end{equation}
where $\alpha_{s,u,p}$ is the complex path gain, $N_{s,u}$ denotes the number of propagation paths with $p=0$ representing the line-of-sight (LoS) path, $v_{s,u,p}$ is the Doppler shift, and $\tau_{s,u,p}$ the propagation delay. The antenna radiation pattern is given as $G({\theta}_{s,u,p}^{el})=\sqrt{\frac{3}{4\pi}}\cos({\theta}_{s,u,p}^{el})$. The array response vector at the satellite is given as $\mathbf{a}(\boldsymbol{\theta}_{s,u,p}) \in \mathbb{C}^{M\times 1}$, where $\boldsymbol{\theta}_{s,u,p}=[\theta_{s,u,p} ^{az}, \theta_{s,u,p} ^{el}]^T$ denotes the angle-of-departure (AoD), comprising both azimuth and elevation angles. The array response vector is given by
\begin{equation}
    \mathbf{a}(\boldsymbol{\theta}_{s,u,p}) = e^{-j2\pi \phi_{s,u,p}^{h}\mathbf{m}(M_h)} \otimes e^{-j2\pi \phi_{s,u,p}^{v}\mathbf{m}(M_v)}
\end{equation}
where $\mathbf{m}(M)=[0,\cdots,M-1]^T$, $\otimes$ denotes the Kronecker product, $\phi_{s,u,p}^{h}=d\cos\theta_{s,u,p}^{az}\cos\theta_{s,u,p}^{el} /\lambda$, and $\phi_{s,u,p}^{v}=d\sin\theta_{s,u,p}^{az}\cos\theta_{s,u,p}^{el} /\lambda$. Here, $d$ is the antenna spacing, and $\lambda$ denotes the carrier wavelength.

%Next, we exploit some key characteristics of the LEO satellite channels to simplify the channel model \cite{11,hanif2025}. 
Due to the high orbital altitude of LEO satellites, all multipath components share approximately the same AoD as the LoS path, resulting in identical array responses across paths. Hence, $\mathbf{a}(\boldsymbol{\theta}_{s,u})=\mathbf{a}(\boldsymbol{\theta}_{s,u,p}),\forall p$. Moreover, Doppler shifts  $v_{s,u,p}$ originate from both satellite and UT mobility: $v_{s,u,p} = v^{\text{sat}}_{s,u,p} + v^{\text{UT}}_{s,u,p}$, where the satellite-induced Doppler shift is common across paths: $v^{\text{sat}}_{s,u}=v^{\text{sat}}_{s,u,p},\forall p$, while the UT-induced Doppler shift varies with the UT's motion.
%Let the differential delay of $p$-th path relative to the LoS path be represented as $\Delta\tau_{s,u,p}=\tau_{s,u,p}-\tau_{s,u,0}$. 
Accounting for these characteristics, the channel model in (\ref{ch1}) can be rewritten as the equivalent LoS channel as follows~\cite{zhang2025enabling}
\begin{equation}
\mathbf{h}_{s,u}[\ell,k] = \alpha_{s,u}[k]e^{j2\pi(\ell Tv^{\text{sat}}_{s,u} - k\Delta f\tau_{s,u,0})}G({\theta}_{s,u}^{el})\mathbf{a}(\boldsymbol{\theta}_{s,u}),
    \label{ch_final}
\end{equation}
where $\alpha_{s,u}[k]=\sum_{p=0}^{N_{s,u}} \alpha_{s,u,p}e^{j2\pi(\ell Tv^{\text{UT}}_{s,u,p} - k\Delta f\Delta\tau_{s,u,p})}$ denotes the composite channel gain, which is modeled as a Rician random variable with Rician factor $\kappa _{s,u}$ and average power $\mathbb{E}[|\alpha_{s,u}[k]|^2]=\gamma _{s,u}[k]$ \cite{12}. Although $\alpha_{s,u}[k]$ varies over time due to Doppler shift induced by UT motion, we assume it is slowly varying in most practical scenarios and omit its dependence on $\ell$, henceforth. The real and imaginary parts of $\alpha_{s,u}[k]$ are i.i.d real-valued Gaussian random variables, each with mean $\bar{\alpha}_{s, u}[k]$ and variance $\beta_{s, u}[k]$, where
\begin{equation}
    \bar{\alpha}_{s, u}[k]=\sqrt{\frac{\kappa_{s, u} \gamma_{s, u}[k]}{2\left(1+\kappa_{s, u}\right)}}, \beta_{s, u}[k]=\frac{\gamma_{s, u}[k]}{2\left(1+\kappa_{s, u}\right)}.
    \label{scsi}
\end{equation}

The large-scale path loss, $\gamma _{s,u}[k]$, is given as \cite{16,zheng2024leo,zhang2025enabling}:
\begin{equation}
    -10 \log _{10} \gamma_{s, u}=\gamma_{s, u}^{\mathrm{FS}}+\gamma_{s, u}^{\mathrm{SF}}+\gamma_{s, u}^{\mathrm{CL}}+\gamma_{s, u}^{\mathrm{AB}}+\gamma_{s, u}^{\mathrm{SC}} \, [\mathrm{dB}],
    \label{large_PL}
\end{equation}
where $\gamma_{s, u}^{\mathrm{FS}}=20\log _{10}d_{s,u}+20\log _{10}(f_c+k\Delta f)-147.55$ is the free-space path loss, with $d_{s,u}$ as the distance between the satellite and the UT. $\gamma_{s, u}^{\mathrm{SF}}$ is the shadow fading loss and $\gamma_{s, u}^{\mathrm{CL}}$ represents the clutter loss. $\gamma_{s, u}^{\mathrm{AB}}$ captures atmospheric absorption effects and $\gamma_{s, u}^{\mathrm{SC}}$ is the tropospheric scintillation attenuation.

In this work, we assume satellite-side Doppler and delay compensation, as commonly adopted in the LEO literature~\cite{12,zhang2025enabling,cellfreentn,hanif2025}, enabled by knowledge of the satellite position and velocity from two-line element (TLE) files~\cite{celestrak2024tle} and the UT position, obtained through LEO-based positioning~\cite{hanif2025,zheng2024leo} or global navigation satellite system (GNSS) and fed back to the satellite. %\footnote{Position feedback may be slightly outdated due to propagation and feedback latency. At LEO ranges of around 500 km, one-way propagation is under 2 ms; even at 20 m/s, a UT moves less than 0.04 m during this interval, negligible relative to the link distance. Thus, geometry-dependent statistics and statistical CSI remain essentially unchanged, allowing modest update rates (sub-second to multi-second, depending on mobility).}. 
Thus, the effective downlink channel in (\ref{ch_final}) reduces to
\begin{equation}
   \mathbf{h}_{s,u}[k] = \alpha_{s,u}[k]G({\theta}_{s,u}^{el})\mathbf{a}(\boldsymbol{\theta}_{s,u}).
    \label{ch_final1}
\end{equation}

\subsection{Signal Model}
The received signal by the $u$-th UT on the $k$-th subcarrier during the $\ell$-th OFDM symbol is given by
\begin{equation}
\begin{aligned}
y_u[\ell,k] &= \sum_{s=1}^{S}\mathbf{h}_{s,u}^{\mathrm{T}}[k]\mathbf{F}_{s}\mathbf{W}_{s}\,\mathbf{s}[\ell,k]+\mathrm{n}_u[\ell,k],\\
&=\sum_{s=1}^S \alpha_{s, u}[k] \mathbf{g}_{s, u}^{\mathrm{T}}[k] \mathbf{w}_{s, u}[k] \mathrm{s}_u[\ell, k]+\\
&\underbrace{\sum_{u^{\prime} \neq u}^U \sum_{s=1}^S \alpha_{s, u}[k] \mathbf{g}_{s, u}^{\mathrm{T}}[k] \mathbf{w}_{s, u^{\prime}}[k] \mathrm{s}_{u^{\prime}}[\ell, k]}_ \text {Inter-user interference (IUI)}+\mathrm{n}_u[\ell,k],
\label{signal1}
\end{aligned}
\end{equation}
where $\mathbf{F}_s=[\mathbf{f}_{s, 1}, \ldots, \mathbf{f}_{s, M_{\mathrm{RF}}}] \in \mathbb{C}^{M \times M_{\mathrm{RF}}}$ and $\mathbf{W}_s=[\mathbf{w}_{s, 1}, \ldots, \mathbf{w}_{s, U}] \in \mathbb{C}^{M_{\mathrm{RF}} \times U}$ denote the analog and digital beamformers at the $s$-th satellite, respectively. The transmit symbol vector for $U$ UTs is $\mathbf{s}[\ell, k]=\left[\mathrm{s}_1[\ell, k], \ldots, \mathrm{s}_U[\ell, k]\right]^{\mathrm{T}} \sim \mathcal{C} \mathcal{N}\left(\mathbf{0}_U, \mathbf{I}_U\right)$. $\mathbf{g}_{s, u}=\mathbf{F}_s^{\mathrm{T}}G({\theta}_{s,u}^{el})\mathbf{a}(\boldsymbol{\theta}_{s,u})$, and $\mathrm{n}_u[\ell,k]\sim\mathcal{C}\mathcal{N}(0,\sigma ^2)$ denotes additive white Gaussian noise. Here, $\sigma ^2=N_0\Delta f$ with $N_0$ being the noise power spectral density (PSD).

\section{DL-AIDED CENTRALIZED BEAMFORMING}\label{sec:proposed_cent}
This section presents the proposed DL-aided hybrid beamforming framework for cooperative multi-LEO SATCOM. The proposed approach relies solely on sCSI, employs a simple yet effective analog beamformer for beam alignment, and utilizes a CNN for optimizing digital beamformer design to reduce computational complexity.
\begin{figure*}[!b]
\begin{subequations}\label{eq:omega}
\begin{align}
\Omega &=
\frac{\left|\mathbb{E}\left[\sum_{s=1}^{S}\alpha_{s,u}[k]\mathbf{g}_{s,u}^{\top}\mathbf{w}_{s,u}[k]\right]\right|^{2}}
{\mathbb{V}\left[\sum_{s=1}^{S}\alpha_{s,u}[k]\mathbf{g}_{s,u}^{\top}\mathbf{w}_{s,u}[k]\right]+\sum_{u'\neq u}^{U}\mathbb{E}\left[\left|\sum_{s=1}^{S}\alpha_{s,u}[k]\mathbf{g}_{s,u}^{\top}\mathbf{w}_{s,u'}[k]\right|^{2}\right]+\sigma^{2}},
\label{eq:omega_a}\\
&=
\frac{\left|\sum_{s=1}^{S}\bar{\alpha}_{s,u}[k]\mathbf{g}_{s,u}^{\top}\mathbf{w}_{s,u}[k]\right|^{2}}
{\sum_{s=1}^{S}\beta_{s,u}[k]\left|\mathbf{g}_{s,u}^{\top}[k]\mathbf{w}_{s,u}[k]\right|^{2}+\sum_{u'\neq u}^{U}\mathbf{w}_{u'}^{\mathrm{H}}[k]\mathbf{T}_{u}[k]\mathbf{w}_{u'}[k]+\sigma^{2}}.
\label{eq:omega_b}
\end{align}
\end{subequations}
\vspace{-3mm}
\end{figure*}
\subsection{Analog Beamformer Design}
Considering the limited onboard computational capabilities of LEO satellites, a simple and efficient analog beamformer design~\cite{liang2014low,nasir2020hybrid,zhang2025enabling} is adopted. Specifically, the analog beamformer at the $s$-th satellite is given as
\begin{equation}
   \mathbf{F}_s= [\mathbf{a}^{*}(\boldsymbol{\theta}_{s,1}), \ldots, \mathbf{a}^{*}(\boldsymbol{\theta}_{s,U})],
   \label{analogBF}
\end{equation}
where $(\cdot)^*$ denotes the conjugate operation. Since the AoDs can be determined from the positions of the satellite and UTs~\cite{zheng2024leo,hanif2025}, the analog beamformer $\mathbf{F}_s$ can be constructed locally at each satellite and inherently satisfies the unit-modulus power constraint. This design achieves effective beam alignment toward the UTs, yielding performance close to fully digital beamforming solutions~\cite{nasir2020hybrid}. An additional advantage of this simple design approach is that the analog beamformers are constructed directly from the satellite-UT geometry, leaving only the digital beamformers to be learned by the CNN. Consequently, the beamforming decision variables lie in the $M_{\rm RF}$-dimensional RF-chain domain rather than the $M$-dimensional antenna domain. For $U$ transmitted streams, this reduces the number of complex variables by a factor of $M/M_{\rm RF}$.
\begin{figure*}[t!]
    \centering
    \includegraphics[width=0.9\textwidth]{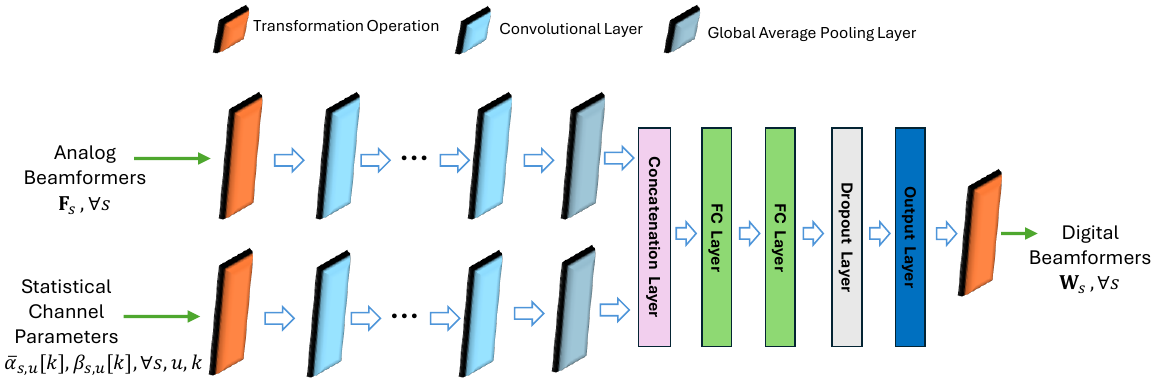}
    \caption{Architecture of the proposed CNN for predicting digital beamformers.}
    \label{fig:CNN}
\end{figure*}
\vspace{-0.2cm}
\subsection{Problem Formulation for Digital Beamformer Design}
In the cooperative multi-LEO SATCOM setting, the locally constructed analog beamformers $\mathbf{F}_s,\forall  s$ and the sCSI parameters are sent to a central satellite via the inter-satellite links (ISLs). %\footnote{ISLs are typically high-speed free-space optical links and are assumed ideal in this work. Their impact, along with the analysis of different ISL topologies, is beyond the scope of this work.}.
The central node then computes the digital beamformers $\mathbf{W}_s,\forall s$ by maximizing the sum rate across all UTs. To enable beamformer design under sCSI, we optimize the ergodic rate instead of the instantaneous rate. Due to the lack of a closed-form expression, the lower bound of the ergodic rate, namely the hardening bound, is optimized~\cite{caire2018ergodic,marzetta2016fundamentals}. Accordingly, the achievable rate lower bound for the $u$-th UT on the $k$-th subcarrier is given by
\begin{equation}
R_u^{LB}=\log _2(1+\Omega),
\label{rate}
\end{equation}

% \begin{equation} \footnotesize
% \begin{aligned}
%      \Omega & = \frac{\left|\mathbb{E}\left[\sum_{s=1}^S \alpha_{s, u}[k] \mathbf{g}_{s, u}^{\top} \mathbf{w}_{s, u}[k]\right]\right|^2}{\mathbb{V}\left[\sum_{s=1}^S \alpha_{s, u}[k] \mathbf{g}_{s, u}^{\top} \mathbf{w}_{s, u}[k]\right]\!\!+\!\!\sum_{u^{\prime} \neq u}^U \mathbb{E}\left[\left|\sum_{s=1}^S \alpha_{s, u}[k] \mathbf{g}_{s, u}^{\top} \mathbf{w}_{s, u^{\prime}}[k]\right|^2\right]\!\!+\!\!\sigma^2}, \\
%      &= \frac{\left|\sum_{s=1}^S \bar{\alpha}_{s, u}[k] \mathbf{g}_{s, u}^{\top} \mathbf{w}_{s, u}[k]\right|^2}{\sum_{s=1}^S \!\beta_{s, u}[k]\left|\mathbf{g}_{s, u}^{\top}[k] \mathbf{w}_{s, u}[k]\right|^2\!\!\!+\!\!\sum_{u^{\prime} \neq u}^U \mathbf{w}_{u^{\prime}}^{\mathrm{H}}[k] \mathbf{T}_{u^{\prime}}[k] \mathbf{w}_{u^{\prime}}[k]\!+\!\sigma^2}.
%      \label{omega}
% \end{aligned}
% \end{equation}
Here, $\Omega$ is given in~\eqref{eq:omega}. Note that~\eqref{eq:omega_b} follows directly from~\eqref{eq:omega_a} through straightforward algebraic manipulation; the intermediate steps are omitted for brevity. $\mathbf{w}_u[k]=[\mathbf{w}_{1, u}^{\mathrm{T}}[k], \ldots, \mathbf{w}_{S, u}^{\mathrm{T}}[k]]^{\mathrm{T}}$ and $\mathbf{T}_u[k] \in \mathbb{C}^{M_{\mathrm{RF}} \times M_{\mathrm{RF}}}$ is a block matrix whose $(i,j)$-th block  ($i, j \in \{1,2,\cdots,S\}$) is given by 
\begin{equation}
    \mathbf{T}_u^{i, j}[k]= \begin{cases}\bar{\alpha}_{i, u}^*[k] \bar{\alpha}_{j, u}[k] \mathbf{g}_{i, u}^* \mathbf{g}_{j, u}^{\mathrm{T}}, & i \neq j, \\ \gamma_{i, u}[k] \mathbf{g}_{i, u}^* \mathbf{g}_{i, u}^{\mathrm{T}}, & i=j,\end{cases}
\end{equation}
where $\left[\mathbf{T}_u[k]\right]_{1+(i-1) M_{\mathrm{RF}}: i M_{\mathrm{RF}}, 1+(j-1) M_{\mathrm{RF}}: j M_{\mathrm{RF}}}=\mathbf{T}_u^{i, j}[k]$. 
It is evident from (\ref{rate}) that the ergodic rate depends solely on sCSI, which can be obtained using (\ref{scsi}). The digital beamformer design problem is thus formulated as
\begin{equation}
\max _{\mathbf{W}_s} \sum_{u=1}^U R_u^{\mathrm{LB}}\quad\text{s.t.}\,\,
\left\|\mathbf{F}_s \mathbf{W}_s\right\|_{\mathrm{F}}^2 \leq \frac{P_s}{K}, \forall s,
\label{prob}
\end{equation}
where $P_s$ is the power budget of the $s$-th satellite.

\subsection{DL-Aided Digital Beamformer Design}
To avoid the high computational complexity associated with solving the coupled nonconvex problem in (\ref{prob}), this work proposes a CNN to directly learn the optimal digital beamformers from the analog beamformers, i.e., from the satellite-UT geometry, and the sCSI parameters.

\subsubsection{Architecture of the CNN}
The architecture of the proposed CNN is illustrated in Fig.~\ref{fig:CNN}. It comprises two parallel convolutional branches whose outputs are fused and subsequently fed into fully connected (FC) layers. The inputs to the network include the analog beamformers $\mathbf{F}_s$ and the sCSI parameters $\bar{\alpha}_{s, u}[k]$ and $\beta_{s,u}[k],\forall s,u,k$, where $\mathbf{F}_s$ is given by (\ref{analogBF}) and the sCSI is obtained using (\ref{scsi}). The outputs are the desired optimal digital beamformers $\mathbf{W}_s,\forall s$.

The convolutional layers are responsible for extracting and learning spatial features, while the FC layers learn the nonlinear mappings between the extracted features and the digital beamformers. Separate convolutional branches are employed to account for the complex-valued nature of $\mathbf{F}_s$, and the real-valued sCSI parameters $\bar{\alpha}_{s, u}[k]$ and $\beta_{s,u}[k]$. The first branch comprises four convolutional layers with $64, 32, 16,$ and $8$ filters, while the second branch employs three convolutional layers with $32, 16,$ and $8$ filters. The branch outputs are concatenated and passed through two FC layers, a dropout layer, and finally an output layer. All convolutional layers use $3\times3$ filter size with 'same' padding and unit stride, followed by batch normalization and LeakyReLU activation. The two FC layers contain $64$ and $2048$ neurons.

\subsubsection{Data Preprocessing and Postprocessing} \label{dataprocess}
The pre/post-processing steps are depicted by the transformation operations in Fig. \ref{fig:CNN}. During preprocessing, the small magnitudes of the sCSI parameters due to large propagation distances are normalized as $\bar{\alpha}_{s, u}[k]=\bar{\alpha}_{s, u}[k]/\bar{\alpha}_{max}, \beta_{s,u}[k]=\beta_{s,u}[k]/\beta_{max}$, where $\bar{\alpha}_{max},\beta_{max}$ represent the maximum values over the training set. To meet the input constraints of the convolutional layers, each complex-valued analog beamformer $\mathbf{F}_s$ is mapped into two real-valued channels, while each normalized $\bar{\alpha}_{s, u}[k]$ and $\beta_{s,u}[k]$ is assigned to separate channels. In postprocessing, the network output is mapped back to the complex domain to obtain $\mathbf{W}_s,\forall s$, followed by normalization $\mathbf{W}_s=\sqrt{\frac{P_s}{K}} \frac{\mathbf{W}_s}  {\left\|\mathbf{F}_s \mathbf{W}_s\right\|_{\mathrm{F}}}$ to satisfy the power constraint in (\ref{prob}).
\vspace{0.1cm}
\subsubsection{CNN Training}
The proposed CNN is trained using an unsupervised learning approach \cite{bishop2006pattern}, thereby enabling the network to learn the mapping between the optimum digital beamformers and the inputs (sCSI and analog beamformers) without requiring computationally expensive optimization algorithms for obtaining target labels for training. Since the digital beamformer design problem in (\ref{prob}) aims to maximize the ergodic sum rate, we define the loss function per training batch as the negative of  the ergodic sum rate
\begin{equation}
\mathcal{L}(\Theta_{Net})=-\frac{1}{B} \sum_{b=1}^B \sum_{u=1}^U R_u^{\mathrm{LB}},
\end{equation}
where $\Theta_{Net}$ and $B$ are the network parameters and batch size, respectively. 
We adopt the adaptive moment estimation (ADAM) algorithm \cite{adam} to minimize the loss function and update the model parameters. The dataset is composed of analog beamformers $\mathbf{F}_s$ and the sCSI parameters $\bar{\alpha}_{s, u}[k]$ and $\beta_{s,u}[k]$. For brevity of notation, the subcarrier index is omitted in the remainder of the paper. The dataset at the central satellite is represented as
\begin{equation}
\mathcal{D} = \left\{ \mathbf{F}_s,\; \bar{\alpha}_{s,u},\; \beta_{s,u} \right\}, \forall s,u.
\label{eq:vfl_dataset}
\end{equation}

\subsection{Complexity and Communication Overhead Analysis}
\label{sec:centDL_complexity}
In contrast to optimization-based methods, DL-based algorithms involve both the offline training and online inference costs. For the centralized DL scheme, the computationally intensive optimization is shifted to the offline training stage, whereas online beamforming only requires a forward pass through the trained CNN. Let $T=\min(M_{\rm RF},U)$, the inference complexity of the proposed CNN is dominated by the convolutional layers and the fully connected layers and scales as%The inference complexity is associated with processing the analog beamformers $\mathbf{F}_s\in\mathbb{C}^{M\times M_{\rm RF}}$, the statistical channel parameters of the $U$ UTs, and generating the digital beamformers $\mathbf{W}_s\in\mathbb{C}^{M_{\rm RF}\times T}$. Since the numbers of convolutional filters, kernel dimensions, and hidden-layer neurons are fixed architectural parameters, the online complexity scales as
\begin{equation}
\mathcal{C}_{\rm DL}^{\rm on}=\mathcal{O}\left(S(MM_{\rm RF}+U+M_{\rm RF}T)\right).
\end{equation}
Considering that backward propagation requires approximately twice the computations of forward propagation for the dominant convolutional and fully connected operations~\cite{jung2019restructuring}, the offline training complexity can be calculated as
\begin{equation}
    \mathcal{C}_{\rm DL}^{\rm off}\approx 3E_{\rm DL}|\mathcal{D}|\mathcal{C}_{\rm DL}^{\rm on},
\end{equation}
where $E_{\rm DL}$ and $|\mathcal{D}|$ denote the number of training epochs and dataset size, respectively.

The centralized scheme requires the analog beamformers and statistical channel parameters to be transmitted to the central node, while the resulting digital beamformers are subsequently returned to the satellites via the ISLs. With three real-valued statistical channel parameters per satellite-UT link and representing each complex coefficient by two real scalars, the communication overhead for the central and edge satellites is given by
\begin{subequations}\label{eq:cent_comp_DL}
\begin{align}
\mathcal{B}_{\rm DL}^{\rm edge}&=2MM_{\rm RF}+3U,\label{eq:cent_comp_DL_edge}\\
\mathcal{B}_{\rm DL}^{\rm cent}&=2(S-1)M_{\rm RF}T.
\label{eq:cent_comp_DL_server}
\end{align}
\end{subequations}

\section{FL STRATEGIES FOR SCALABLE DISTRIBUTED BEAMFORMING: VFL FRAMEWORK}\label{sec:vfl}
As LEO constellations continue to scale, centralized processing becomes increasingly challenging due to the growing computational burden at the central processor, the signaling overhead and latency associated with collecting information from multiple satellites, and potential data privacy concerns. FL has emerged as a promising approach for enabling distributed intelligence in large-scale networks. In this work, we introduce two FL strategies for distributed beamforming in networked LEO satellites that aim to address the scalability concerns associated with the centralized approach. It is pertinent to highlight that these FL strategies also maximize the ergodic rate, rely only on sCSI, and do not require iCSI. The VFL-based strategy is presented in this section, while the HFL-based strategy is covered in the next section.

\subsection{VFL-based Distributed Beamforming}
We propose a partially decentralized beamforming framework based on VFL for cooperative LEO satellite networks. During the offline training phase, each satellite trains a local CNN using its locally available sCSI and analog beamformers, while a central server coordinates the training process through a global loss function. Once trained, the local models can generate the corresponding digital beamformers online with low computational complexity and without requiring full global sCSI at each satellite. Hence, the training process is partially decentralized while the inference stage is fully decentralized.

In the considered scenario, the information available at each satellite is restricted to its local links with the served users. Hence, the $s$-th satellite possesses only its local sCSI and associated analog beamformers, whereas the complete network information is distributed across all satellites. Although the satellites observe the same set of users and employ the same types of input features, the corresponding feature values are different at each satellite because they are determined by the satellite-specific satellite-UT links. Therefore, no individual satellite has access to the complete set of observations required to evaluate the globally coupled beamforming objective. This distributed data structure is compatible with the VFL paradigm, in which multiple clients hold complementary local views of the same samples and jointly contribute to the global learning task. Leveraging this structure, the proposed VFL framework trains satellite-specific DNNs to cooperatively design the digital beamformers using only local information during inference.

\subsection{VFL Local Dataset Generation}
\label{sec:vfl_data}
Unlike the pilot-based iCSI acquisition methods, the local dataset at each satellite is constructed directly from the sCSI and analog beamformer. Specifically, once the $s$-th satellite determines the AoDs $\boldsymbol{\theta}_{s,u}$ towards the UTs from its own position and the UT positions, it locally constructs its analog beamformer $\mathbf{F}_s$ via~(\ref{analogBF}) and its sCSI parameters $\bar{\alpha}_{s,u}[k]$ and $\beta_{s,u}[k]$ via~(\ref{scsi}). The local dataset at satellite $s$ is represented by
\begin{equation}
\mathcal{D}^{(s)} = \left\{ \mathbf{F}_s,\; \bar{\alpha}_{s,u},\; \beta_{s,u} \right\}, \forall u.
\label{eq:vfl_dataset}
\end{equation}

\subsection{VFL Local Model Architecture}
\label{sec:vfl_cnn}
Each satellite deploys a local CNN based on the architecture in Fig. \ref{fig:CNN}, with three key modifications. First, the input dimensionality is reduced from the global feature set of size $O(S)$ used by the centralized scheme to the local, $S$-independent feature set $\mathcal{D}^{(s)}$ in~\eqref{eq:vfl_dataset}. Second, the output layer of the $s$-th local CNN predicts only the corresponding local digital beamformer
$\mathbf{W}_s$, rather than the full stack $\{ \mathbf{W}_s\}_{s=1}^{S}$
produced by the centralized scheme. Lastly, the size of the second FC layer is reduced to $1024$ to lower the complexity of the local models. The pre-processing and post-processing steps are identical to those of Section~\ref{dataprocess}.

\subsection{Training of the VFL Framework}
\label{sec:vfl_training}
\begin{figure}%[H]
    \centering
    \includegraphics[width=0.49\textwidth]{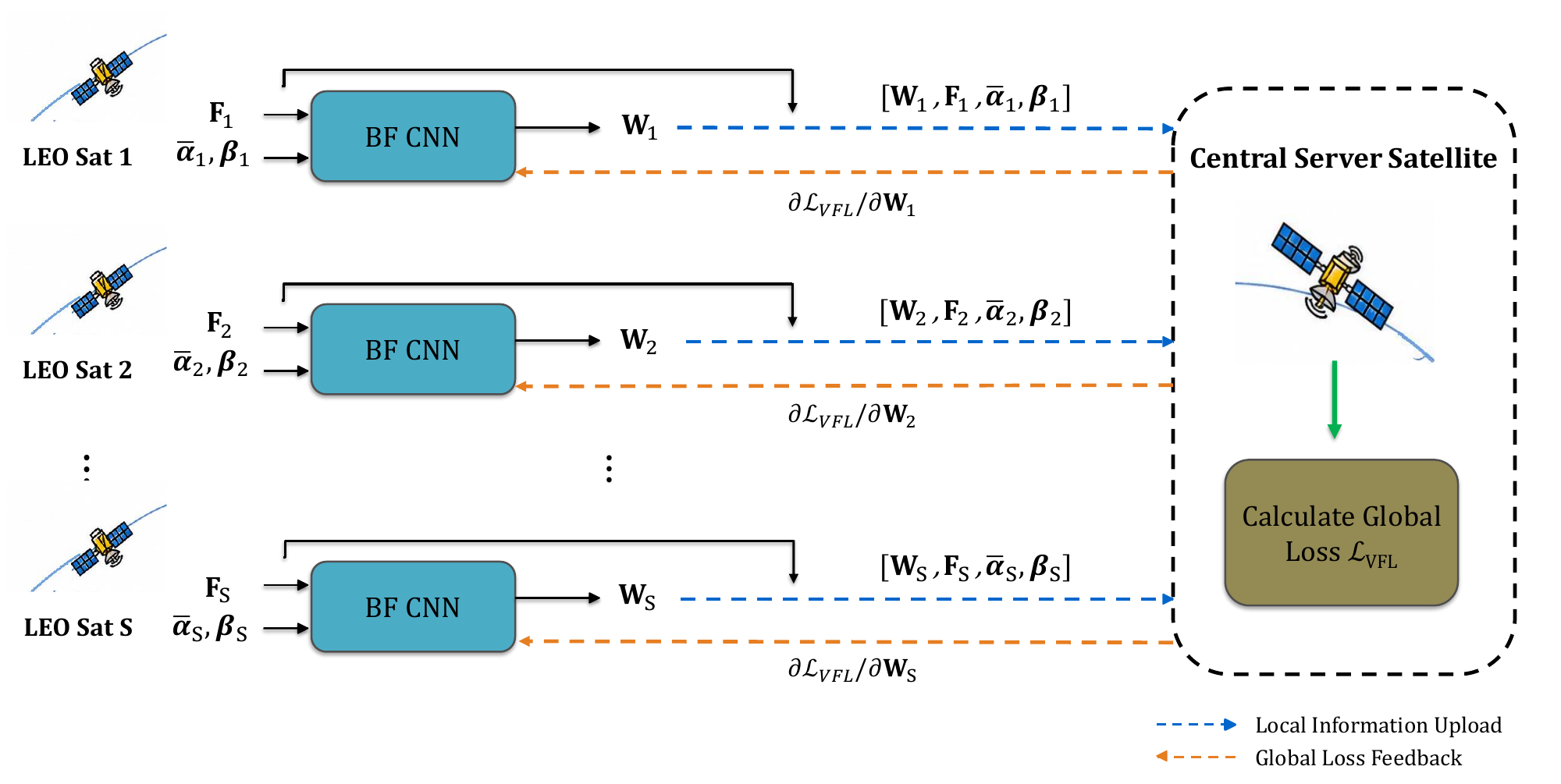}
    \caption{VFL training framework for distributed beamforming in cooperative LEO networks.}
    \label{fig:vfl}
\end{figure}

The training framework for VFL is depicted in Fig. \ref{fig:vfl}.
Because the ergodic sum rate objective
in~\eqref{rate} is intrinsically coupled across all
$S$ satellites through $\Omega$ in~\eqref{eq:omega}, no single satellite can evaluate the true training loss using only its local dataset. Under the proposed VFL approach, a central node (a designated LEO or GEO master satellite, reachable by all $S$ satellites) aggregates the per-satellite quantities to reconstitute the global loss, while each satellite is responsible for updating its own local model parameters. Under the proposed VFL framework, each satellite learns to design the local beamformer through the following iterative steps.

\begin{enumerate}
\item \textit{Forward Propagation:} At global round $T$, each satellite $s$ uses the $i$-th local training sample to design its digital beamformer using the local CNN model
\begin{equation}
\mathbf{W}_s = f\!\left( \mathbf{F}_s^{(i)},\, \bar{\alpha}^{(i)}_{s,u},\,
\beta^{(i)}_{s,u} \,;\, \omega_s^{(T)} \right), \quad \forall u,
\label{eq:vfl_forward}
\end{equation}
where $\omega_s^{(T)}$ denotes the model parameter set of the local CNN at the $T$-th global round.

\item \textit{Local Uploading:} Each satellite uploads its
independently designed digital beamformer $\mathbf{W}_s$ together with the corresponding local input $\mathcal{D}^{(s),(i)}$ to the central node over the ISL.

\item \textit{Global Loss Calculation:} Upon receiving
$\{\mathbf{W}_s, \mathcal{D}^{(s),(i)}\}_{s=1}^{S}$ from all satellites, the central node aggregates the locally generated information from all participating satellites and evaluates the global training loss as
\begin{equation}
\mathcal{L}(\Theta_{VFL}) = -\frac{1}{B} \sum_{b=1}^B \sum_{u=1}^{U} R_u^{\mathrm{LB}},
\label{eq:vfl_global_loss}
\end{equation}
where $\Theta_{VFL} = \{\omega_s\}_{s=1}^{S}$ denotes the collection of the parameters of all local models. The central node subsequently computes the loss gradient with respect to each locally generated beamformer, $\partial\mathcal{L}/\partial\mathbf{W}_s$, and feeds it back to the
corresponding satellite, where backpropagation is performed to update the local model.

\item \textit{Backward Propagation:} Each satellite performs backward propagation using the chain rule, propagating the gradient of~\eqref{eq:vfl_global_loss} with respect to its own parameters $\omega_s$ only. The gradient of the global loss with respect to the local model parameters is obtained as
\begin{equation}
\nabla_{\omega_s}\mathcal{L}(\Theta_{VFL})=
\frac{\partial\mathcal{L}}{\partial\mathbf{W}_s}
\frac{\partial\mathbf{W}_s}{\partial\omega_s},
\label{eq:vfl_chain_rule}
\end{equation}
Subsequently, the ADAM algorithm is used to update the local model parameters
\begin{equation}
\omega_s^{(T+1)}
=\operatorname{Adam}\!\left(
\omega_s^{(T)}, \nabla_{\omega_s}\mathcal{L}(\Theta_{\mathrm{VFL}}^{(T)}), \eta\right),
\label{eq:vfl_update}
\end{equation}
where $\eta$ denotes the learning rate.
\end{enumerate}

Each satellite maintains an independent local CNN model and the $S$ models are jointly trained using the global VFL loss $\mathcal{L}(\Theta_{VFL})$. Once trained, each satellite retains its local model $\omega_s$ and performs
inference using only its own local inputs, with no further need for ISL exchange. The overall procedure is summarized in
Algorithm~\ref{alg:vfl}.

\begin{algorithm}[t]
\caption{Proposed VFL Framework for Networked LEO Satellite Distributed Beamforming}
\label{alg:vfl}

\mbox{\hspace{0.5em}}\textbf{Offline Training:}\\
\mbox{\hspace{1em}}\textbf{Input:} local features $\mathcal{D}^{(s),(i)}, \! \forall s\!\!\in\!\!\{1,\dots,S\},$$ \forall i=\mbox{\hspace{1em}}1,\ldots,|\mathcal{D}^{(s)}|$\\
\mbox{\hspace{1em}}\textbf{Initialize:} $\omega_1^{(0)}, \omega_2^{(0)}, \dots, \omega_S^{(0)}$\\
\mbox{\hspace{1em}}\textbf{for} global round $T=1,2,\dots$ \textbf{do}\\
\mbox{\hspace{2em}}\textbf{Forward Propagation:} each satellite designs its \\ 
\mbox{\hspace{2em}} beamformer $\mathbf{W}_s$ using the local model~\eqref{eq:vfl_forward}\\
\mbox{\hspace{2em}}\textbf{Global Loss:} the central node computes the global \\
\mbox{\hspace{2em}} loss $\mathcal{L}(\Theta_{VFL})$ using the collected local information~\eqref{eq:vfl_global_loss}\\
\mbox{\hspace{2em}}\textbf{Backward Propagation:} using the global loss informa-\\ 
\mbox{\hspace{2em}} tion, each satellite updates its local model~\eqref{eq:vfl_update}\\
\mbox{\hspace{1em}}\textbf{end for}\\
\mbox{\hspace{1em}}\textbf{Output:} local beamformers $\mathbf{W}_s, \forall s\in\{1,\dots,S\}$\\
\mbox{\hspace{0.5em}}\textbf{Online Beamforming:}\\
\mbox{\hspace{1.2em}}$\mathbf{W}_s=f\!\left(\mathcal{D}^{(s)};\omega_s\right),\;\forall s\in\{1,\dots,S\}$
\end{algorithm}

\subsection{VFL Complexity and Communication Overhead Analysis}
\label{sec:vfl_complexity}
For the proposed VFL scheme, the CNN inference is now performed locally at each satellite. Since each local network processes the satellite-specific analog beamformer and sCSI and generates a digital beamformer, its online computational complexity scales as
\begin{equation}
\mathcal{C}_{\rm VFL}^{\rm on}=\mathcal{O}\left(MM_{\rm RF}+U+M_{\rm RF}T\right).
\end{equation}
Consequently, the offline training complexity at each edge satellite becomes
\begin{equation}
   \mathcal{C}_{\rm VFL,edge}^{\rm off}\approx3E_{\rm VFL}|\mathcal{D}^{(s)}|\mathcal{C}_{\rm VFL}^{\rm on},
\end{equation}
where $E_{\rm VFL}$ and $|\mathcal{D}^{(s)}|$ denote the number of training epochs and local dataset size, respectively.
The offline training complexity at the central satellite, also evaluating global loss and gradients, becomes
\begin{equation}
    \mathcal{C}_{\rm VFL,cent}^{\rm off}=\mathcal{C}_{\rm VFL,edge}^{\rm off}+\mathcal{O}(E_{\rm VFL}|\mathcal{D}^{(s)}|SUM_{RF}T).
\end{equation} 

During offline training, the edge satellite uploads local analog beamformer, sCSI, and predicted digital beamformer to the server, whereas the server returns the corresponding output gradient. Hence, the offline ISL communication overhead is given by
\begin{subequations}
\begin{align}
\mathcal{B}_{\rm VFL,edge}^{\rm off}&=E_{\rm VFL}|\mathcal{D}^{(s)}|\left(MM_{\rm RF}+U+M_{\rm RF}T\right),\\
\mathcal{B}_{\rm VFL,cent}^{\rm off}&=E_{\rm VFL}|\mathcal{D}^{(s)}|(S-1)M_{\rm RF}T.
\end{align}
\end{subequations}

Once training is completed, each satellite generates its beamformer using only locally available information and, therefore, $\mathcal{B}_{\rm VFL}^{\rm on}=0$.

\section{FL STRATEGIES FOR SCALABLE DISTRIBUTED BEAMFORMING: HFL FRAMEWORK}
\label{sec:hfl}
While the VFL framework eliminates the need for global data collection during online deployment, it still requires
every satellite to upload its local features $\mathcal{D}^{(s)}$ and
designed beamformer $\mathbf{W}_s$ to a central node, and the offline training procedure itself remains only
partially decentralized. 
To further reduce the ISL communication overhead and eliminate the need for such information exchange, we propose another partially decentralized beamforming framework based on HFL. During the offline training phase, each satellite independently trains a local CNN using its own locally available channel information and the proposed local loss function, while a central server periodically aggregates the locally updated model parameters to obtain a common global model. In contrast to VFL, the proposed HFL framework requires only the periodic exchange of model parameters, while the local features and beamformers remain at the satellites, thereby reducing communication overhead and preserving data privacy. Once trained, the global model is deployed at all satellites, which can independently generate their corresponding digital beamformers online using only locally available data. Hence, the HFL training process is partially decentralized, while the inference stage is fully decentralized.

To enable independent local training, however, the globally coupled loss function must be suitably decoupled. Toward this end, we propose a novel locally computable loss function that allows each satellite to optimize its beamforming model using only its own locally available information, thereby enabling the proposed HFL framework.
\vspace{-0.15cm}
\subsection{HFL Proposed Decentralized Loss Function}
\label{sec:hfl_loss}
The globally achievable sum rate in \eqref{eq:omega} cannot be evaluated at an individual LEO satellite, since the corresponding SINR depends on the jointly transmitted signals of all $S$ satellites. In particular, the desired signal contains the coherently combined contributions of the serving satellites, while the denominator includes cross-satellite interference terms associated with the off-diagonal covariance components $\mathbf{T}_{u}^{i,j}[k]$, $i\neq j$. Such information is not locally available under the HFL paradigm, where each satellite trains using only its locally observed sCSI and beamformer variables. Consequently, a locally computable surrogate objective is required for decentralized model training.

When $M_{\rm RF}<U$, satellite $s$ can simultaneously transmit only $T=M_{\rm RF}$ data streams. Let $\mathcal{U}_s$ denote the set of UTs served by satellite $s$, with $|\mathcal{U}_s|=T$, and let $\tilde{\mathcal{U}}_s$ denote the remaining non-served UTs. The local achievable SINR of a served UT $u\in\mathcal{U}_s$ is constructed by retaining only the contribution of satellite $s$ and the interference generated by the other streams transmitted by the same satellite. Accordingly, the local SINR is written as
\begin{equation}
\Omega_{s,u}^{\mathrm{loc}}
=
\frac{
\left|
\bar{\alpha}_{s,u}
\mathbf{g}_{s,u}^{\top}
\mathbf{w}_{s,u}
\right|^2
}{
\beta_{s,u}
\left|
\mathbf{g}_{s,u}^{\top}
\mathbf{w}_{s,u}
\right|^2
+
\displaystyle
\sum_{\substack{u'\in\mathcal{U}_s\\u'\neq u}}
\gamma_{s,u}
\left|
\mathbf{g}_{s,u}^{\top}
\mathbf{w}_{s,u'}
\right|^2
+
\sigma^2
},
\,\,
u\in\mathcal{U}_s,
\label{eq:hfl_local_sinr_mrf}
\end{equation}
where the second term in the denominator represents the intra-satellite IUI among the UTs served by satellite $s$. The corresponding locally achievable sum rate is
\begin{equation}
R_s^{\mathrm{loc}}
=
\sum_{u\in\mathcal{U}_s}
\log_2
\left(
1+\Omega_{s,u}^{\mathrm{loc}}
\right).
\label{eq:hfl_local_rate_mrf}
\end{equation}

Although \eqref{eq:hfl_local_rate_mrf} can be evaluated exclusively from the local information available at satellite $s$, maximizing it alone does not fully account for the interference generated in the cooperative network. In particular, the local rate objective only accounts for interference among the UTs in $\mathcal{U}_s$. The interference radiated by satellite $s$ toward the UTs in $\tilde{\mathcal{U}}_s$ does not enter \eqref{eq:hfl_local_sinr_mrf}, since these UTs are not locally served and therefore do not contribute to $R_s^{\mathrm{loc}}$. Nevertheless, these same UTs may be served by other satellites and the interference generated toward them contributes to the globally coupled IUI when the independently learned beamformers are simultaneously employed across the network.

To explicitly account for this effect without requiring any information from the remaining satellites, we introduce an interference-leakage-to-noise regularizer (ILNR). For satellite $s$, the leakage power generated toward a non-served UT $u'\in\tilde{\mathcal{U}}_s$ due to the beam intended for a served UT $u\in\mathcal{U}_s$ is given by
\begin{equation}
I_{s,u'}^{\mathrm{leak}}
=
\gamma_{s,u'}
\left|
\mathbf{g}_{s,u'}^{\top}
\mathbf{w}_{s,u}
\right|^2.
\label{eq:hfl_pairwise_leakage}
\end{equation}
Based on \eqref{eq:hfl_pairwise_leakage}, the proposed ILNR is defined as
\begin{equation}
\mathcal{L}_{s}^{\mathrm{leak}}
=
\frac{1}{T(U-T)}
\sum_{u'\in\tilde{\mathcal{U}}_s}
\sum_{u\in\mathcal{U}_s}
\frac{\gamma_{s,u'}
\left|\mathbf{g}_{s,u'}^{\top}\mathbf{w}_{s,u}\right|^2}{\sigma^2},
\label{eq:hfl_leakage_mrf}
\end{equation}
where the normalization by $T(U-T)$ converts the aggregate interference leakage into an average over all served/non-served UT pairs. This prevents the magnitude of the regularizer from scaling directly with the number of UTs, thereby facilitating its use across different values of $M_{\rm RF}$ and $U$. Furthermore, normalization by $\sigma^2$ yields a dimensionless leakage-to-noise measure and directly reflects the significance of the generated interference relative to the receiver noise floor. Thus, interference components below the noise floor have relatively limited significance, whereas interference that becomes comparable to or larger than the noise level is penalized more strongly.

An important distinction exists between the IUI appearing in \eqref{eq:hfl_local_sinr_mrf} and the leakage term in \eqref{eq:hfl_leakage_mrf}. The former contains only the interference generated among UTs that are simultaneously served by satellite $s$, i.e.,
\begin{equation}
I_{s,u}^{\mathrm{intra}}
=
\sum_{\substack{u'\in\mathcal{U}_s\\u'\neq u}}
\gamma_{s,u}
\left|
\mathbf{g}_{s,u}^{\top}
\mathbf{w}_{s,u'}
\right|^2,
\
u\in\mathcal{U}_s,
\end{equation}
and is therefore already incorporated implicitly through the local rate objective. In contrast, \eqref{eq:hfl_leakage_mrf} penalizes interference generated toward UTs outside $\mathcal{U}_s$, which is completely absent from the local achievable rate. Consequently, the leakage regularizer does not duplicate the local IUI term; rather, it introduces an additional optimization incentive that accounts for the interference footprint created by satellite $s$ beyond its own served-user set.

The proposed leakage term does not attempt to reconstruct the unavailable cross-satellite interference components in \eqref{eq:omega}, since doing so would require access to the beamformers and sCSI of the other satellites and would violate the decentralized HFL architecture. Instead, it suppresses the locally generated interference projections that contribute to the global IUI once the transmissions of different satellites coexist over the same spectrum. Hence, $\mathcal{L}_{s}^{\mathrm{leak}}$ acts as a locally computable surrogate for interference-aware beamformer learning in the absence of instantaneous global information.

The resulting local HFL training objective at satellite $s$ is therefore formulated as
\begin{equation}
\mathcal{L}_{s}
\left(
\boldsymbol{\Theta}_{\mathrm{HFL}}
\right)
=
\frac{1}{B}
\sum_{b=1}^{B}
\left[
-
R_{s,b}^{\mathrm{loc}}
+
\lambda_{\mathrm{leak}}
\mathcal{L}_{s,b}^{\mathrm{leak}}
\right],
\label{eq:hfl_proposed_loss}
\end{equation}
where $B$ denotes the local batch size, $\boldsymbol{\Theta}_{\mathrm{HFL}}$ represents the parameters of the local HFL model, and $\lambda_{\mathrm{leak}}\geq0$ controls the tradeoff between locally achievable rate maximization and outgoing interference suppression. Setting $\lambda_{\mathrm{leak}}=0$ recovers local-rate-based HFL training, whereas $\lambda_{\mathrm{leak}}>0$ explicitly encourages each satellite to reduce the interference generated toward unserved UTs. The value of $\lambda_{\mathrm{leak}}$ can be set to zero for a noise-dominant scenario or when $M_{\rm RF}=U$, while $\lambda_{\mathrm{leak}}>0$ for an interference-dominant scenario.

Importantly, every quantity appearing in \eqref{eq:hfl_proposed_loss} is available locally at satellite $s$. Therefore, the proposed loss preserves the decentralized nature of HFL training and introduces no additional inter-satellite exchange. Following the local models' training, the satellite models are aggregated into a global model at the central node.
\vspace{-0.2cm}
\subsection{HFL Local Dataset Generation and Model Architecture}
The local dataset construction and CNN architecture follow the same design principles described in Sections~\ref{sec:vfl_data} and~\ref{sec:vfl_cnn}, respectively.
\vspace{-0.2cm}
\subsection{Training of the HFL Framework}
\label{sec:hfl_training}
Based on the proposed decentralized loss function in~\eqref{eq:hfl_proposed_loss}, the objective of HFL is to learn a common global model from the distributed dataset $\mathcal{D}=\{\mathcal{D}^{(s)}\}_{s=1}^{S}$. Accordingly, the global optimization problem is formulated as
\begin{equation}
\min_{\omega}\sum_{s=1}^{S}\frac{N_s}{N}\mathcal{L}_s(\omega)
\quad\text{s.t.}\quad
\left\|\mathbf{F}_s\mathbf{W}_s\right\|_F^2\leq\frac{P_s}{K},\;\forall s,
\label{eq:hfl_global_problem}
\end{equation}
where $N_s=|\mathcal{D}^{(s)}|$ denotes the number of training samples available at satellite $s$ and $N=\sum_{s=1}^{S}N_s$ is the total number of training samples. With the HFL framework, \eqref{eq:hfl_global_problem} is solved collaboratively without sharing the local datasets. At each communication round, every satellite optimizes a local copy of the global model using its own dataset, after which the locally updated model parameters are aggregated at the central node using the FedAvg algorithm~\cite{flbasic}. The iterative training procedure for the proposed HFL framework is as follows.
%The training framework for HFL is depicted in Fig.~\ref{fig:hfl}. Based on the proposed local loss function in~\eqref{eq:hfl_proposed_loss}, the satellites collaboratively train a common global model using the FedAvg algorithm~\cite{flbasic}, without exchanging their local datasets. The iterative training procedure for the proposed HFL framework is described as follows.
\begin{figure}%[H]
    \centering
    \includegraphics[width=0.49\textwidth]{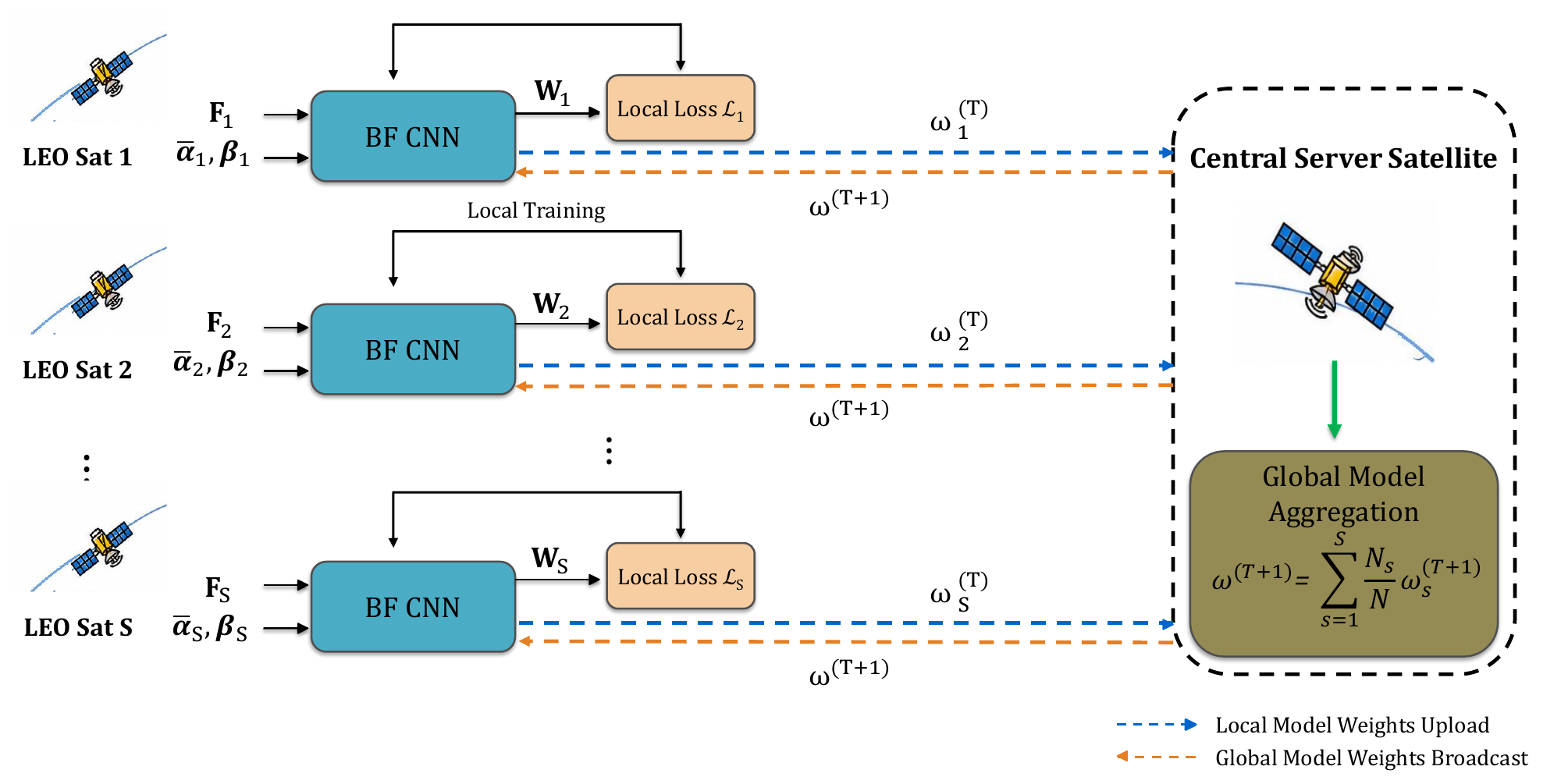}
    \caption{HFL training framework for distributed beamforming in cooperative LEO networks.}
    \label{fig:hfl}
\end{figure}

\begin{enumerate}
\item \textit{Global Model Initialization and Broadcast:} The central node initializes a global model $\omega^{(0)}$ and broadcasts it to all $S$ satellites over the ISLs.
\item \textit{Local Training:} 
Upon receiving the latest global model $\omega^{(T)}$ at the $T$-th global round, each satellite $s$ initializes its local model using the current global parameters, i.e., $\omega_s^{(T)(0)}=\omega^{(T)}$. It then performs $I$ local iterations minimizing the proposed local loss in~\eqref{eq:hfl_proposed_loss} over its local dataset $\mathcal{D}^{(s)}$ and updating the local model using ADAM optimizer as follows
\begin{equation}
\omega_s^{(T+1)(t+1)}
=\operatorname{Adam}\!\left(
\omega_s^{(T)(t)}, \nabla_{\omega_s}\mathcal{L}_{s}(\Theta_{\mathrm{HFL}}^{(T)(t)}), \eta\right),
\label{eq:hfl_update}
\end{equation}
where $t=0,\dots,I-1$ and $\eta$ denotes the learning rate.
\item \textit{Local Model Upload:} After local training, each satellite uploads its updated model parameters $\omega_s^{(t+1)}$ to the central node.
\item \textit{Global Model Aggregation:} The central node aggregates the locally updated models using the FedAvg algorithm~\cite{flbasic} as follows
\begin{equation}
\omega^{(T+1)}=\sum_{s=1}^{S}\frac{N_s}{N}\omega_s^{(T+1)},
\label{eq:hfl_aggregation}
\end{equation}
where $N_s=|\mathcal{D}^{(s)}|$ and $N=\sum_{s=1}^{S}N_s$. Consequently, although each satellite trains only against its own local information, periodic FedAvg aggregation implicitly couples the $S$ local learning problems through a shared parameterization $\omega$, allowing the resulting ensemble of satellite-specific models to benefit from the global information.
\end{enumerate}

The underlying principle is that minimizing the local loss functions across all satellites collectively drives the global objective~\eqref{eq:hfl_global_problem} toward its minimum. Unlike the VFL framework, the local datasets $\mathcal{D}^{(s)}$ remain at the local satellite throughout \emph{both} training and online deployment under HFL, and the central node never observes any satellite's sCSI or designed beamformer, which further reduces the communication
overhead and improves data privacy relative to VFL. The overall
procedure is summarized in Algorithm~\ref{alg:hfl}.
\begin{algorithm}[t]
\caption{Proposed HFL Framework for Networked LEO Satellite Distributed Beamforming}
\label{alg:hfl}
\mbox{\hspace{0.5em}}\textbf{Offline Training:}\\
\mbox{\hspace{1em}}\textbf{Input:} local features $\mathcal{D}^{(s),(i)}, \! \forall s\!\!\in\!\!\{1,\dots,S\},$$ \forall i=\mbox{\hspace{1em}}1,\ldots,|\mathcal{D}^{(s)}|$\\
\mbox{\hspace{1em}}\textbf{Initialize:} global model $\omega^{(0)}$\\
\mbox{\hspace{1em}}\textbf{for} global round $T=1,2,\dots$ \textbf{do}\\
\mbox{\hspace{2em}}central node broadcasts global model $\omega^{(T)}$ \\ 
\mbox{\hspace{2em}} \textbf{for} local round $t=1,2,\dots$ \textbf{do}\\
\mbox{\hspace{3em}}\textbf{Local Training:} each satellite minimizes its local\\ 
\mbox{\hspace{3em}} loss~\eqref{eq:hfl_proposed_loss} via~\eqref{eq:hfl_update}\\
\mbox{\hspace{2em}} \textbf{end for}\\
\mbox{\hspace{2em}}satellites upload updated parameters $\omega_s^{(T+1)}$ to server\\
\mbox{\hspace{2em}}\textbf{Global Aggregation:} $\omega^{(T+1)} \leftarrow \sum_{s=1}^{S}\frac{N_s}{N}\omega_s^{(T+1)}$\\
\mbox{\hspace{1em}}\textbf{end for}\\
\mbox{\hspace{1em}}\textbf{Output:} local beamformers $\mathbf{W}_s, \forall s\in\{1,\dots,S\}$\\
\mbox{\hspace{0.5em}}\textbf{Online Beamforming:}\\
\mbox{\hspace{1.2em}}$\mathbf{W}_s=f\!\left(\mathcal{D}^{(s)};\omega_s\right),\;\forall s\in\{1,\dots,S\}$
\end{algorithm}

\subsection{HFL Complexity and Communication Overhead Analysis}
\label{sec:hfl_complexity}
For the proposed HFL scheme, both loss evaluation and model training are performed locally, while the central satellite aggregates the model parameters using FedAvg. Consequently, the online per-satellite inference complexity is
\begin{equation}
\mathcal{C}_{\rm HFL}^{\rm on}=\mathcal{O}\left(MM_{\rm RF}+U+M_{\rm RF}T\right),
\end{equation}
and the corresponding offline training complexity is given a
\begin{equation}
    \mathcal{C}_{\rm HFL,edge}^{\rm off}\approx3E_{\rm HFL}^{\rm loc}|\mathcal{D}^{(s)}|\mathcal{C}_{\rm HFL}^{\rm on},
\end{equation}
where $E_{\rm HFL}^{\rm loc}$ and $|\mathcal{D}^{(s)}|$ denote the number of local training epochs and local dataset size, respectively.
Denoting $|\omega|$ the number of trainable model parameters, the offline training complexity at the central satellite, also performing FedAvg, becomes
\begin{equation}
    \mathcal{C}_{\rm HFL,cent}^{\rm off}=\mathcal{C}_{\rm HFL,edge}^{\rm off}+\mathcal{O}(E_{\rm HFL}^{\rm glo}S|\omega|),
\end{equation} 
where $E_{\rm HFL}^{\rm glo}$ represents the number of global rounds.

During offline training, HFL exchanges model parameters between satellites and the central server at each global round. Thus, its communication overhead depends on the model size and number of global rounds, rather than the number of training samples. Hence, the offline ISL communication overhead is given by
\begin{equation}
\mathcal{B}_{\rm HFL,edge}^{\rm off}=E_{\rm HFL}^{\rm glo}|\omega|,\,\,
\mathcal{B}_{\rm HFL,cent}^{\rm off}=E_{\rm HFL}^{\rm glo}(S-1)|\omega|.
\end{equation}

Like VFL, no ISL communication is required during online beamforming, i.e., $\mathcal{B}_{\rm HFL}^{\rm on}=0$. Therefore, both proposed FL schemes require no ISL information exchange for online beamformer generation once training is completed.

% \begin{table}[t]
% \centering
% \caption{Comparison of Communication Overhead and Computational Complexity}
% \label{tab:overhead}
% \resizebox{\columnwidth}{!}{
% \begin{tabular}{lcc}
% \toprule
% \textbf{Scheme} & \textbf{Training-Phase} & \textbf{Online} \\
%  & \textbf{Comm. Overhead} & \textbf{Complexity} \\
% \midrule
% Centralized (Sec.~\ref{sec:centralized}) & --- & $O(MUS+SU+SM_{RF}U)$ \\
% VFL (Sec.~\ref{sec:vfl}) & $O\!\left(ST(MM_{RF}+M_{RF}U+UK)\right)$ & $O(MU+U+M_{RF}U)$ \\
% HFL (Sec.~\ref{sec:hfl}) & $O\!\left(2ST|\omega|/E\right)$ & $O(MU+U+M_{RF}U)$ \\
% \bottomrule
% \end{tabular}}
% \end{table}
% }
\section{NUMERICAL RESULTS AND DISCUSSION}\label{sec:results}
\subsection{Simulation Setup}
\begin{figure}%[H]
    \centering
    \includegraphics[width=0.48\textwidth]{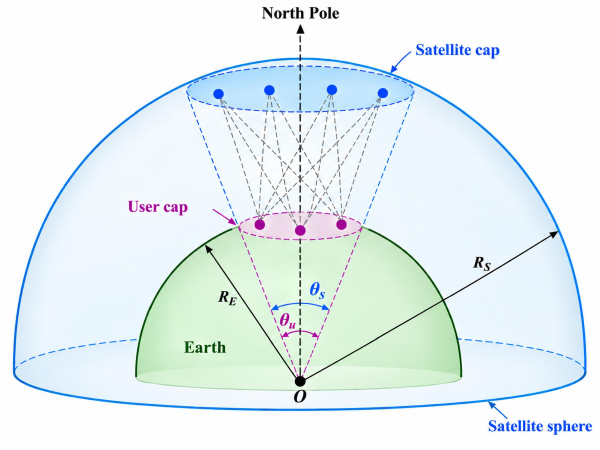}
    \caption{Simulation scenario for a single realization. LEO satellites and UTs are independently generated according to HPPPs on spherical surfaces of radii $R_S=R_E+H$ and $R_E$, respectively. Blue and magenta dots indicate the selected satellites and UTs, respectively.}
    \label{fig:scen1}
\end{figure}

In the simulations, the Earth is modeled as a sphere with a radius 
$R_E=6400$ km, and a spherical coordinate system centered at the Earth's center. Different LEO satellite orbit altitudes $H$ are considered during simulations. For each scenario realization, the LEO satellites and UTs are independently generated according to homogeneous Poisson point processes (HPPP) on spherical surfaces of radii $R_S=R_E+H$ and $R_E$ with densities $\lambda_S=3\times10^{-12}$ m$^{-2}$ and $\lambda_U=4\times10^{-11}$ m$^{-2}$, respectively~\cite{SG}. This stochastic geometry model provides statistically independent and spatially diverse network realizations, allowing the proposed beamforming schemes to be evaluated under a wide range of uncorrelated satellite-UT geometries and reducing dependence of the reported performance on any particular deterministic deployment~\cite{SG}. Afterwards, $U$ UTs and $S$ satellites are randomly selected from two spherical caps of angular radii $6^{\circ}$ and $10^{\circ}$, respectively, centered over the same service region. The simulation setup is illustrated in Fig.~\ref{fig:scen1}. The large-scale path loss $\beta_{s, u}$ is calculated as per (\ref{large_PL}). Atmospheric absorption $\gamma_{s, u}^{\mathrm{AB}}$ is calculated according to the International Telecommunication Union (ITU) recommendations~\cite{18}, while tropospheric scintillation $\gamma_{s, u}^{\mathrm{SC}}$ is calculated as per the empirical model provided in~\cite{zheng2024leo}. For LoS-dominant scenarios, the effects of $\gamma_{s, u}^{\mathrm{CL}}$ and $\gamma_{s, u}^{\mathrm{SF}}$ are negligible and are therefore omitted~\cite{al2020modeling}. Each satellite has $M_{\mathrm{RF}}= U$ RF chains. Other important simulation parameters are given in Table~\ref{tab:sim_parameters}. Details of the dataset and important training parameters for the proposed schemes are presented in Table~\ref{tab:training_parameters}.
\begin{table}%[!t]
\renewcommand{\arraystretch}{1.2}
\centering
\caption{\MakeUppercase{Simulation Parameters}}
\label{tab:sim_parameters}
\begin{tabular}{l c}
\toprule
\textbf{Parameter} & \textbf{Value} \\
\midrule
Number of LEO satellites $S$ & $10$ \\
Number of UTs $U$ & $40$ \\
Orbit altitude $H$ & $500$ km \\
Carrier frequency $f_c$ & $12.7$ GHz (Ku band) \\
Subcarrier spacing $\Delta f$ & $120$ kHz \\
Subcarrier number $K$ & $256$ \\
Power budget at LEO satellite $P_s$ & $45-60$ dBm \\
Satellite array size $M = M_h \times M_v$ & $16 \times 16$ \\
Noise PSD  $N_0$ & $-173.855$ dBm/Hz\\
Noise Figure  $F$ & $10$ dB\\
Rician factor $\kappa _{s,u}$ & $6$ dB\\
\bottomrule
\end{tabular}
\end{table}
% \begin{figure}%[H]
%     \centering
%     \includegraphics[width=0.49\textwidth]{Figures/scenario.pdf}
%     \caption{Simulation scenario for a single realization. LEO satellites and UTs are independently generated according to HPPPs on spherical surfaces of radii $R_S=R_E+H$ and $R_E$, respectively. Red and blue dots indicate the selected satellites and UTs, respectively.}
%     \label{fig:scen}
% \end{figure}
\begin{table*}%[!t]
\renewcommand{\arraystretch}{1.1}
\centering
\caption{\MakeUppercase{Dataset and Training Parameters}}
\label{tab:training_parameters}
%\resizebox{\columnwidth}{!}{
\begin{tabular}{lccc}
\toprule
\textbf{Parameter} & \textbf{Centralized} & \textbf{VFL} & \textbf{HFL}\\
\midrule
Training strategy & Unsupervised & Unsupervised VFL & Unsupervised HFL\\
Number of scenarios & $10{,}000$ & $10{,}000$ & $10{,}000$\\
Training/validation/test split & $75/15/10\%$ & $75/15/10\%$ & $75/15/10\%$\\
Data organization & Centralized dataset & Local datasets & Local datasets\\
Number of local models & -- & $S$ & $S$ local copies\\
Optimizer & ADAM & ADAM & ADAM\\
Learning rate & LR scheduler (initial $10^{-3}$) & LR scheduler (initial $5\times10^{-3}$) & LR scheduler (initial $10^{-4}$)\\
Batch size & $64$ & $128$ & $32$\\
Training epochs & $150$ & $200$ & $20$ \\
Local epochs per global round & -- & -- & $3$\\
\bottomrule
\end{tabular}
\end{table*}

\subsection{Benchmark Schemes}
We evaluate the performance of the three proposed beamforming approaches for networked LEO satellites, referred to as centralized DL, VFL, and HFL for brevity. The proposed schemes are benchmarked against the centralized weighted minimum mean squared error (WMMSE) scheme~\cite{zhang2025enabling}, two partially decentralized WMMSE schemes (WMMSE-Ring and WMMSE-Star) based on ring and start topologies~\cite{zhang2025enabling}, and the DL-based beamforming approach in~\cite{deep1}. The centralized WMMSE solution, whose convergence is established in~\cite{shi2011iteratively}, serves as the optimization-based performance benchmark. The centralized DL scheme provides a learning-based reference while VFL and HFL represent the proposed scalable decentralized implementations. Additionally, conventional linear beamforming baselines, namely maximum ratio transmission (MRT) and zero-forcing (ZF), are included as low-complexity benchmarks under the same cooperative multi-LEO configuration and power constraints. For a fair comparison, both schemes also rely on sCSI. In MRT, each satellite aligns the digital beamformer $\mathbf{w}_{s, u}$ for the $u$-th UT with its equivalent channel $\mathbf {g}_{s,u}$. In ZF, $\mathbf{w}_{s, u}$ is designed to lie in the null space of the equivalent channels of all other UTs, i.e., in the null space of $\left\{\mathbf{g}_{s,j}\right\}_{j\neq u}$.

To highlight the benefit of multi-satellite cooperation, we also consider single-satellite (SS) service baselines, where each UT is served only by its nearest LEO satellite. Under this setting, WMMSE, MRT, and ZF are applied independently, yielding WMMSE-SS, MRT-SS, and ZF-SS, respectively. For WMMSE-SS, each satellite optimizes its beamformer locally without accounting for inter-satellite interference.

\subsection{Performance Evaluation}
\begin{figure}%[H]
    \centering
    \includegraphics[width=0.49\textwidth]{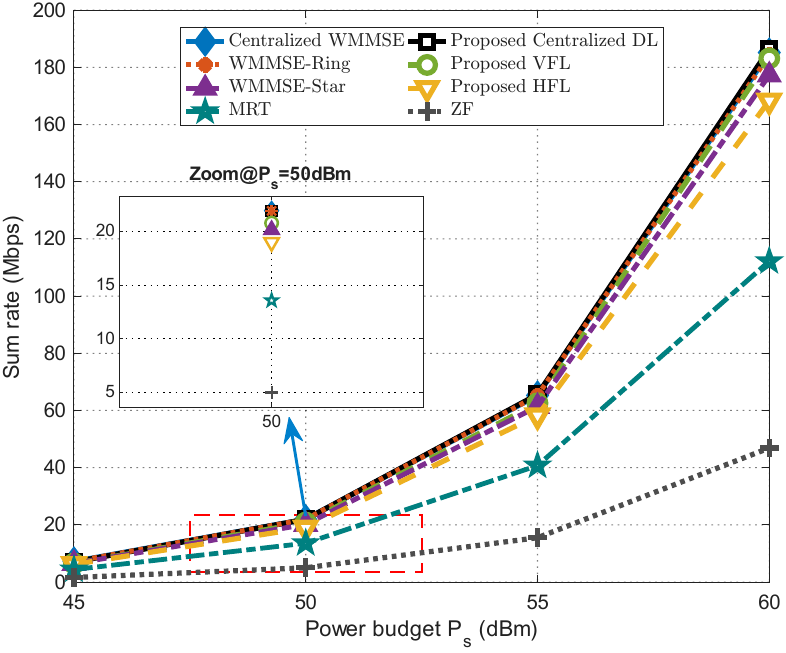}
    \caption{Sum rate of proposed and benchmark schemes versus power budget.}
    \label{fig:res1}
\end{figure}

Fig.~\ref{fig:res1} depicts the sum rate achieved by the proposed approach and the baseline schemes as a function of the per-satellite transmit-power budget. As expected, the sum rate increases with increasing $P_s$ for all schemes. The centralized WMMSE solution provides the optimization benchmark while the centralized DL approach achieves similar performance without requiring iterative computationally expensive optimization during online operation. The proposed VFL and HFL schemes achieve performance close to that of the centralized approaches while substantially reducing the computational burden at the central node and eliminating ISL communication overhead during online beamforming.
VFL closely approaches centralized DL performance through global loss evaluation and gradient feedback at the central server. HFL incorporates cross-satellite information through periodic model aggregation but retains a small performance gap due to its fully decentralized local model training. Both VFL and HFL achieve comparable performance with the partially decentralized WMMSE-Ring and WMMSE-Star schemes while incurring low computational cost and communication overhead. The proposed schemes also outperform the MRT and ZF designs, demonstrating the advantage of directly learning beamformers according to the sum rate objective rather than relying on predetermined linear beamforming rules.%\red{WMMSE sol is sensitive to initialization}

\begin{figure}%[H]
    \centering
    \includegraphics[width=0.49\textwidth]{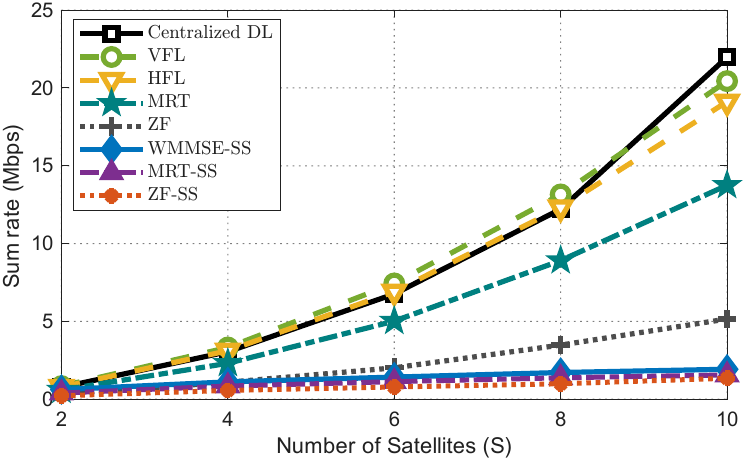}
    \caption{Sum rate under various schemes versus satellite number $S$.}
    \label{fig:gain}
\end{figure}

Compared to the DL-based approach in~\cite{deep1}, which relies on iCSI prediction using a separate neural network followed by another network for beamforming, the proposed approach is more robust and computationally efficient, as it does not rely on iCSI prediction or separate neural networks for iCSI prediction and beamforming. Moreover, the proposed method updates the beamformers when location-dependent sCSI changes, rather than at every coherence interval, and the framework naturally supports cooperative multi-LEO transmission, unlike~\cite{deep1}, which focuses on a single satellite scenario. Fig.~\ref{fig:gain} depicts the performance gain achieved by cooperative satellite transmission. All the schemes employing cooperative transmission outperform the SS service schemes in terms of communication efficiency and the performance gap increases with the increase in number of satellites. Moreover,~\cite{deep1} optimizes the analog beamformers using DL whereas the proposed beamforming framework constructs the analog beamformer directly from the satellite-UT geometry, leaving only the digital beamformers to be learned by the CNN. Consequently, the beamforming decision variables lie in the $M_{\rm RF}$-dimensional RF-chain domain rather than the $M$-dimensional antenna domain. For $U$ transmitted streams, this reduces the number of complex beamforming variables from $MU$ to $M_{\rm RF}U$, corresponding to a reduction by a factor of $M/M_{\rm RF}$.%\red{can add iCSI benchmark and show cooperative gains here}
% Fig.~\ref{fig:fl_convergence} first illustrates the convergence behavior of the proposed learning-based schemes. Since the training objectives of VFL and HFL are different, particularly because HFL employs the locally computable loss in~\eqref{eq:hfl_proposed_loss}, the curves are compared using the global validation sum rate evaluated after each training round rather than their respective training losses. The centralized DL and VFL schemes directly exploit the global sum rate objective during training and consequently provide the strongest learning-based performance. Despite relying only on locally available information for model optimization, HFL converges to a competitive global sum rate, demonstrating that FedAvg can effectively combine the independently learned local beamforming models.

\begin{figure}%[H]
    \centering
    \includegraphics[width=0.49\textwidth]{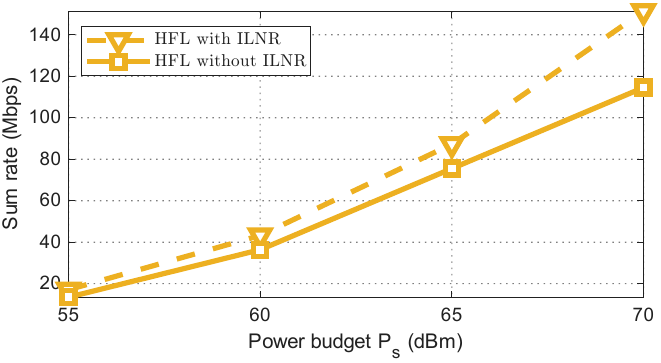}
    \caption{HFL Sum rate (with and without ILNR) versus power budget. $M_{\rm RF}=4$  and $\lambda_{\mathrm{leak}}=5$.}
    \label{fig:ILNR}
\end{figure}

Fig.~\ref{fig:ILNR} assesses the efficacy of the proposed decentralized loss function for HFL in an interference-dominated scenario with $M_{\rm RF}<U$. For this scenario, we adopt a pragmatic distance-based scheduling method for the UTs. The served UTs correspond to the $T$ nearest UTs to the $s$-th satellite, which can be straightforwardly determined by sorting the distances from the UTs to the satellite. To increase the interference, we increase the per-satellite power budget and keep the scenario consistent so that the improvement can only be attributed to the loss function and not to any other changes in the scenario. We additionally evaluate an HFL variant trained using only the local achievable sum rate~\eqref{eq:hfl_local_rate_mrf}, denoted as HFL w/o ILNR. Thus, Fig.~\ref{fig:ILNR} quantifies the impact of the proposed ILNR in HFL scheme. The introduction of ILNR noticeably improves the achievable sum rate and the improvement becomes more significant at higher powers owing to an increase in interference. The result confirms that maximizing the locally achievable rate alone does not sufficiently account for the interference coupling that arises when the independently designed beamformers are simultaneously employed across the cooperative LEO satellite network. Although the ILNR does not explicitly reconstruct the unavailable cross-satellite IUI terms, it directly suppresses the locally generated leakage interference components that contribute to the global IUI. These results validate the efficacy of the proposed interference-aware decentralized local loss function for the HFL framework.
% \red{Fig.~\ref{fig:satellite_number} investigates the effect of increasing the number of cooperating satellites. The achievable sum rate increases as more satellites participate because the cooperative network benefits from additional spatial degrees of freedom and coherent multi-satellite transmission. More importantly, the distributed learning frameworks maintain competitive performance as the network size grows. Unlike the centralized DL approach, whose input, output, and computational burden increase with $S$, each VFL or HFL local model processes only satellite-local information and therefore maintains an $S$-independent onboard inference burden. This behavior highlights the principal scalability advantage of the proposed FL-based beamforming frameworks.}
% If included, Fig.~\ref{fig:res2} illustrates the sum rate performance versus satellite orbit altitude for the proposed and the WMMSE-based approaches. For both schemes, the sum rate decreases as the orbit altitude increases from $500$ km to $1100$ km due to the increased propagation losses. Moreover, the performance gap between the proposed approach and the optimization-based baseline remains marginal across all altitudes and tends to decrease at higher orbits, indicating improved robustness of the proposed sCSI-based DL framework to signal attenuation. This performance degradation can be mitigated by increasing the transmit power budget, increasing the number of antennas at the satellites, or enabling cooperation among additional satellites.
\vspace{-0.35cm}
\subsection{Complexity and Communication Overhead Evaluation}
We provide a detailed comparison of the proposed and benchmark approaches in terms of computational complexity and ISL communication overhead requirements.
We first consider the computational complexity of the centralized WMMSE scheme. The centralized WMMSE scheme requires iterative optimization of the digital beamformers. The computational complexity of each WMMSE iteration is dominated by solving the corresponding quadratically constrained quadratic program and is given in~\cite{zhang2025enabling} as 
\begin{equation}
\mathcal{C}_{\rm WMMSE}=\mathcal{O}\left((SM_{\rm RF}T)^3\right).
\end{equation}

Like the centralized DL scheme, centralized WMMSE also requires the analog beamformers and statistical channel parameters to be transmitted to the central node, while the resulting digital beamformers are subsequently returned to the satellites via the ISLs. Hence, the communication overhead for the central and edge satellites is given by
\begin{subequations}\label{eq:cent_comp_wmmse}
\begin{align}
\mathcal{B}_{\rm WMMSE}^{\rm edge}=\mathcal{B}_{\rm DL}^{\rm edge}&=2MM_{\rm RF}+3U,\label{eq:cent_comp_wmmse_edge}\\
\mathcal{B}_{\rm WMMSE}^{\rm cent}=\mathcal{B}_{\rm DL}^{\rm cent}&=2(S-1)M_{\rm RF}T.
\label{eq:cent_comp_wmmse_server}
\end{align}
\end{subequations}

\begin{figure}%[H]
    \centering
    \includegraphics[width=0.49\textwidth]{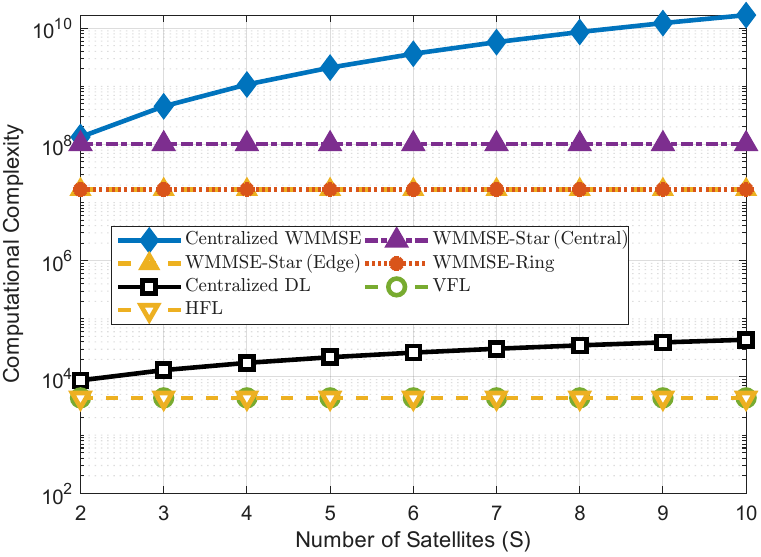}
    \caption{Scaling of the online computational complexity of the proposed and the benchmark schemes versus $S$. Fixed $U=20$ and $M_{\rm RF}=16$.}
    \label{fig:compvsS}
\end{figure}
\begin{figure}%[H]
    \centering
    \includegraphics[width=0.49\textwidth]{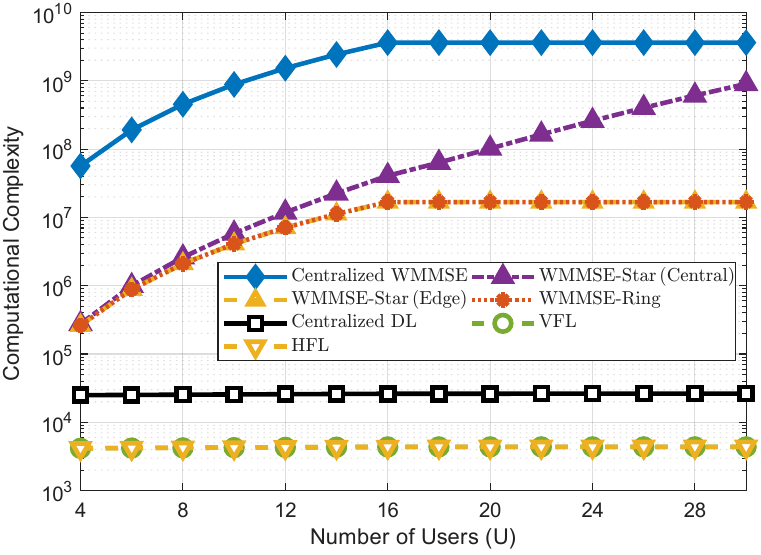}
    \caption{Scaling of the online computational complexity of the proposed and the benchmark schemes versus $U$. Fixed $S=6$ and $M_{\rm RF}=16$.}
    \label{fig:compvsU}
\end{figure}

For the ring and star WMMSE implementations, the per-satellite computational complexity of each local WMMSE update is given by \cite{zhang2025enabling} 
\begin{equation}
\mathcal{C}_{\rm Ring}=\mathcal{C}_{\rm Star}^{\rm edge}=\mathcal{O}\left((M_{\rm RF}T)^3\right).
\end{equation}
The star topology additionally requires consensus at the central satellite using the penalty-dual decomposition (PDD) algorithm, resulting in
\begin{equation}
\mathcal{C}_{\rm Star}^{\rm cent}=\mathcal{O}\left((M_{\rm RF}T)^3+(U^2+2U)^3\right).
\end{equation}
The corresponding per-iteration ISL communication overhead of WMMSE-Ring is $\mathcal{B}_{\rm Ring}=(U^2+2U)$, whereas for WMMSE-Star the edge- and server-satellite overheads are
\begin{equation}
    \mathcal{B}_{\rm Star}^{\rm edge}=(U^2+2U),\qquad\mathcal{B}_{\rm Star}^{\rm cent}=(S-1)(U^2+2U).
\end{equation} 
%These quantities represent the dimensionality of the transmitted auxiliary-variable payload and do not separately count the received payload.

A comparison of the online computational complexity of the proposed and the benchmark schemes is presented in Figs.~\ref{fig:compvsS} and~\ref{fig:compvsU}. The results show that the proposed learning-based schemes scale linearly compared to the benchmark schemes, which scale cubically. Centralized WMMSE exhibits the fastest growth with both $S$ and $U$, while the Star- and Ring-WMMSE schemes still incur relatively high complexity. In contrast, centralized DL grows only linearly, whereas VFL and HFL maintain the lowest per-satellite complexity cost because beamforming is obtained through a single local CNN forward pass. Their advantage becomes more pronounced as the LEO network size increases, demonstrating the scaling advantages of the proposed FL schemes.
\begin{figure}%[H]
    \centering
    \includegraphics[width=0.49\textwidth]{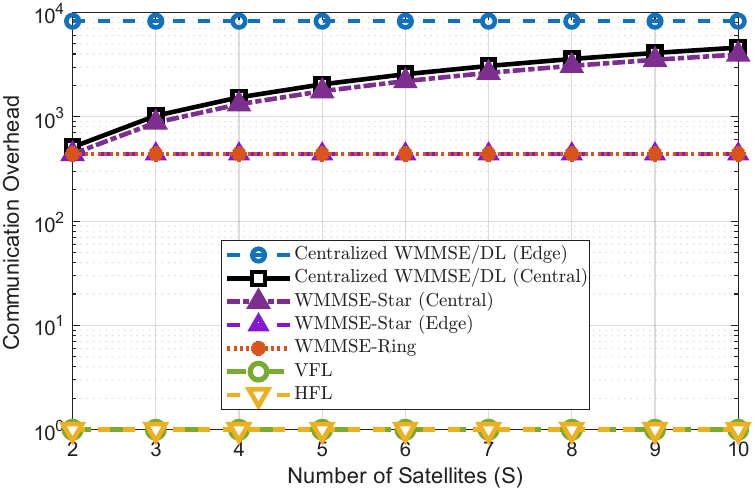}
    \caption{Scaling of the online ISL communication overhead of the proposed and the benchmark schemes versus $S$. Fixed $U=20$ and $M_{\rm RF}=16$.}
    \label{fig:commvsS}
\end{figure}
\begin{figure}%[H]
    \centering
    \includegraphics[width=0.49\textwidth]{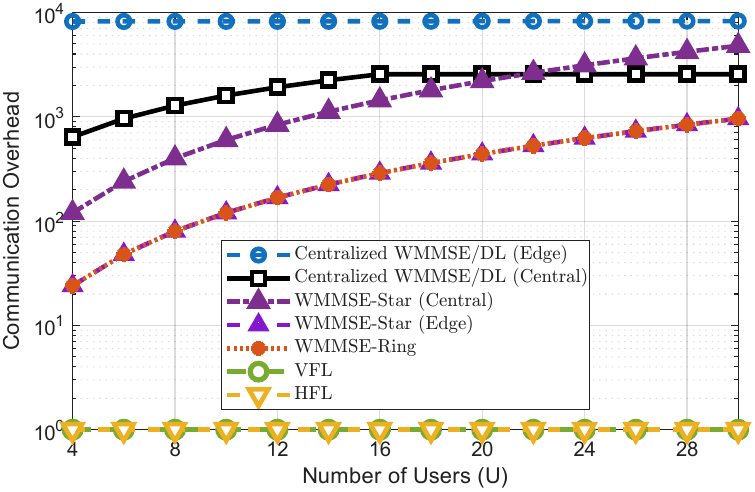}
    \caption{Scaling of the online ISL communication overhead of the proposed and the benchmark schemes versus $U$. Fixed $S=6$ and $M_{\rm RF}=16$.}
    \label{fig:commvsU}
\end{figure}

A comparison of the online ISL communication overhead for the proposed and the benchmark schemes is presented in Figs.~\ref{fig:commvsS} and~\ref{fig:commvsU}. These results further highlight the scalability of the proposed VFL and HFL schemes. Centralized WMMSE and centralized DL incur the highest communication overhead owing to continuous exchange of sCSI parameters and beamformers between the central and edge satellites. WMMSE-Star and WMMSE-Ring approaches require auxiliary variable information exchange, with the ISL overhead increasing with the number of UTs. The ISL overhead of the central satellite in WMMSE-Star increases with both $U$ and $S$. In contrast, the proposed VFL and HFL schemes require no ISL exchange during online beamforming, since inference is performed locally at each satellite. Hence, the proposed FL approaches jointly reduce the online computational burden and eliminate online ISL signaling, making them particularly attractive for large cooperative LEO networks.
\begin{figure}%[H]
    \centering
    \includegraphics[width=0.49\textwidth]{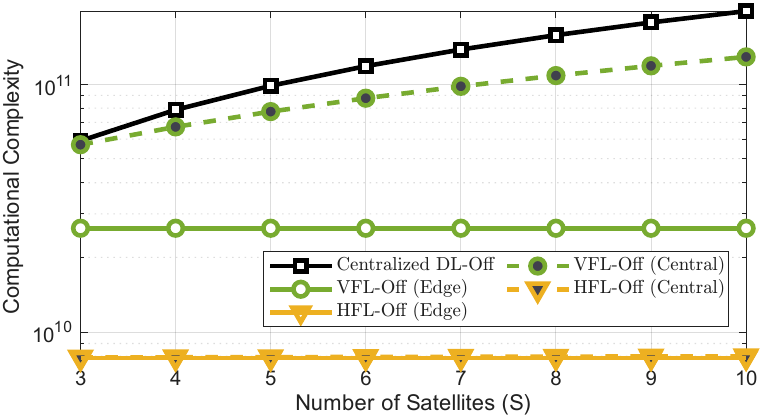}
    \caption {Offline training computational complexity of the proposed schemes versus $S$. Fixed $U=20$ and $M_{\rm RF}=16$.}
    \label{fig:compvsS_off}
\end{figure}
\begin{figure}%[H]
    \centering
    \includegraphics[width=0.49\textwidth]{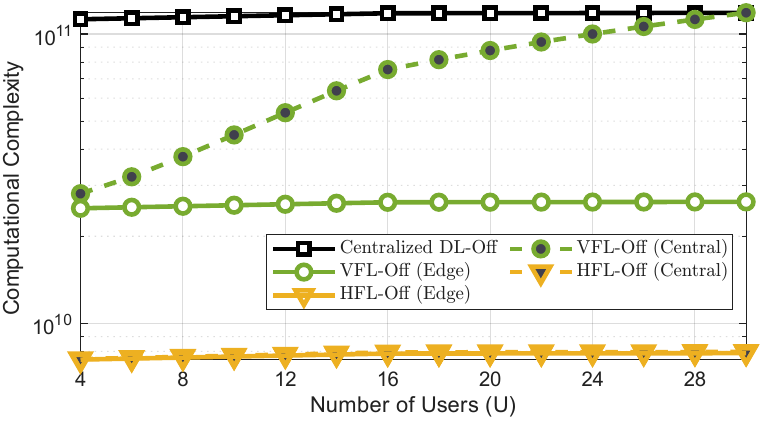}
    \caption{Offline training computational complexity of the proposed schemes versus $U$. Fixed $S=6$ and $M_{\rm RF}=16$.}
    \label{fig:compvsU_off}
\end{figure}

Next, we evaluate the offline training complexity and offline communication overhead of the proposed approaches. Fig.~\ref{fig:compvsS_off} compares the computational complexity of centralized DL, VFL, and HFL during offline training as the number of satellites increases. The complexity of centralized DL grows rapidly with $S$, reflecting the increasing computational burden of centralized processing, while the central server complexity of VFL also increases with the number of participating satellites. In contrast, the edge satellite complexity of VFL remains constant as $S$ increases. HFL exhibits nearly constant complexity at both the edge satellites and the central server, with substantially lower computational requirements than centralized DL and VFL. Similar trends are observed in Fig.~\ref{fig:compvsU_off} as the number of UTs increases. Overall, these results demonstrate the scalability advantages of decentralized approaches over centralized DL, with HFL achieving lower computational complexity and communication overhead than VFL during the offline training stage.

\begin{figure}%[H]
    \centering
    \includegraphics[width=0.49\textwidth]{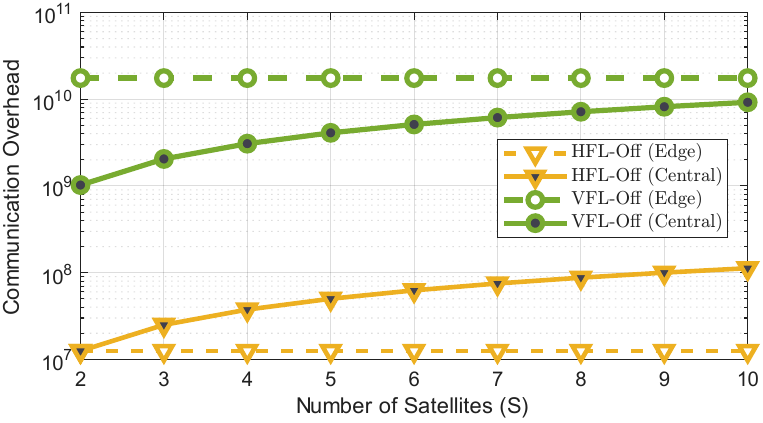}
    \caption {Offline training communication overhead of the proposed VFL and HFL schemes versus $S$. Fixed $U=20$ and $M_{\rm RF}=16$.}
    \label{fig:commvsS_off}
\end{figure}

\begin{figure}[t]
    \centering
    \includegraphics[width=0.49\textwidth]{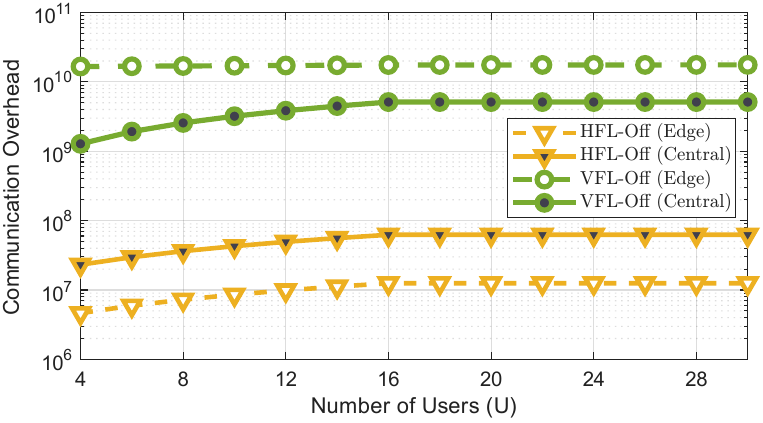}
    \caption{Offline training communication overhead of the proposed VFL and HFL schemes versus $U$. Fixed $S=6$ and $M_{\rm RF}=16$.}
    \label{fig:commvsU_off}
\end{figure}

Fig~\ref{fig:commvsS_off} and Fig.~\ref{fig:commvsU_off} compare the offline training communication overhead of VFL and HFL as the numbers of satellites and UTs increase, respectively. HFL consistently incurs substantially lower overhead at both the edge satellites and the central server. This advantage stems from exchanging fixed-size model parameters, determined solely by the CNN architecture, once every global epoch, rather than exchanging intermediate representations at the sample level as in VFL. Moreover, the offline communication overhead of HFL is independent of the number of antennas $M$, whereas VFL overhead increases with $M$ due to uploading of local input to the central server. As the number of satellites $S$ increases, both methods exhibit the same qualitative trend: edge satellite overhead remains constant, while central server overhead increases with $S$ due to the growing communication requirements for coordinating the participating satellites. Overall, HFL offers substantially lower offline training communication overhead and improved scalability with respect to the number of UTs and LEO network size.

The proposed schemes offer different practical advantages depending on the available computational infrastructure and location information requirements. Centralized DL can be an attractive option when the number of satellites and UTs is relatively small and sufficient computational resources are available at the central satellite, as it eliminates the need to equip individual satellites with GPUs for model training. VFL, on the other hand, only requires the location information of served UTs at each satellite. In contrast, HFL with interference-aware training requires each satellite to have access to the location of both served and non-served UTs. These distinctions highlight that the suitability of each architecture depends not only on its computational and communication requirements but also on the distribution of computational resources and the size of the network.
% \red{
% Table~\ref{tab:complexity_comparison} summarizes these tradeoffs.
% \begin{table}[!t]
% \renewcommand{\arraystretch}{1.15}
% \centering
% \caption{\MakeUppercase{Complexity and Communication Comparison}}
% \label{tab:complexity_comparison}
% \resizebox{\columnwidth}{!}{
% \begin{tabular}{lccc}
% \toprule
% \textbf{Scheme} & \textbf{Online Computation} & \textbf{Offline ISL Exchange} & \textbf{Online ISL Exchange}\\
% \midrule
% WMMSE & $O((SM_{\mathrm{RF}}U)^3)$ & -- & Required\\
% Centralized DL & $O(SC_{\mathrm{loc}})$ & Centralized data & Required\\
% VFL & $O(C_{\mathrm{loc}})$/sat. & $O(ST_{\mathrm{V}}D_{\mathrm{V}})$ & None\\
% HFL & $O(C_{\mathrm{loc}})$/sat. & $O(2ST_{\mathrm{H}}|\omega|)$ & None\\
% \bottomrule
% \end{tabular}}
% \end{table}
% where $D_{\mathrm{V}}=MM_{\mathrm{RF}}+M_{\mathrm{RF}}U+UK$. Overall, the centralized DL framework achieves near-WMMSE performance with substantially lower online computational complexity, while VFL distributes this computation among the participating satellites at the cost of offline feature and gradient exchange. HFL provides the most communication-efficient distributed training architecture by restricting the central node to model aggregation, while the proposed ILNR limits the performance degradation caused by locally decoupled training. The results therefore reveal a clear tradeoff among achievable rate, training communication overhead, and implementation scalability.}

\section{Conclusion}\label{sec:conclusion}
This paper developed scalable sCSI-based beamforming frameworks for cooperative multi-LEO satellite networks. A centralized CNN-based design is first proposed to generate digital beamformers without relying on iCSI prediction or iterative online optimization, and was subsequently extended to VFL- and HFL-based distributed architectures. The VFL framework retains a globally coupled training objective while enabling fully local online inference, whereas the HFL framework relies only on locally available information and FedAvg aggregation. To improve interference awareness in the HFL loss function, an ILNR is introduced to penalize leakage toward non-served UTs using only local information. Numerical results demonstrate that the proposed FL-based schemes achieve competitive sum rate performance with significantly improved scalability.
\bibliographystyle{IEEEtran}
\bibliography{references}

\end{document}